\documentclass[10pt,twocolumn,letterpaper]{article}

\usepackage[pagenumbers]{cvpr}   

\usepackage{cuted} 

\usepackage{currfile} 

\usepackage{caption} 

\usepackage[T1]{fontenc} 
\usepackage{microtype}
\usepackage{tabularx}
\usepackage{multirow}
\usepackage{makecell}
\usepackage{ragged2e}
\usepackage{tikz}
\usetikzlibrary{arrows.meta,decorations.pathreplacing,calc}
\newcolumntype{Y}{>{\RaggedRight\arraybackslash}X}
\newcolumntype{L}[1]{>{\RaggedRight\arraybackslash}p{#1}}
\newcommand{\datasetid}[1]{\texttt{#1}}
\newcommand{\ci}[2]{{\scriptsize[#1,\,#2]}}
\newcommand{\etof}{E$\rightarrow$F}
\newcommand{\ftoe}{F$\rightarrow$E}

\usetikzlibrary{positioning,patterns}

\definecolor{cvprblue}{rgb}{0.21,0.49,0.74}
\definecolor{eegc}{HTML}{EB6834}
\definecolor{fmric}{HTML}{2A78D6}
\definecolor{soft}{HTML}{F3F2EE}
\definecolor{muted}{HTML}{52514E}
\definecolor{excl}{HTML}{A8321A}
\usepackage[pagebackref,breaklinks,colorlinks,allcolors=cvprblue]{hyperref}

\title{NeuroSync-Bench: A Leakage-Aware Benchmark for\\Simultaneous EEG-fMRI Representation Learning}

\author{Dongwook Kim\textsuperscript{1,2,*} \quad Gyutaek Oh\textsuperscript{1,3} \quad Hyungjin Chung\textsuperscript{2} \quad Byung-Hoon Kim\textsuperscript{1,3,4,5,\dag}\\[0.5em]
{\normalsize \textsuperscript{1}Department of Biomedical Systems Informatics, Yonsei University College of Medicine}\\
{\normalsize \textsuperscript{2}Department of Computer Science \& Engineering, Korea University}\\
{\normalsize \textsuperscript{3}Yonsei Institute for Digital Healthcare, Yonsei University}\\
{\normalsize \textsuperscript{4}Department of Psychiatry, Yonsei University College of Medicine}\\
{\normalsize \textsuperscript{5}Institute of Behavioral Sciences in Medicine, Yonsei University College of Medicine}
}

\newcommand{\natexlab}[1]{}
\begin{document}
\crefname{appendix}{App.}{Apps.}
\Crefname{appendix}{Appendix}{Appendices}
\maketitle
{\renewcommand{\thefootnote}{\fnsymbol{footnote}}%
\footnotetext[1]{This work was done while Dongwook Kim was at the Department of Biomedical Systems Informatics, Yonsei University College of Medicine.}%
\footnotetext[2]{Corresponding author: \texttt{egyptdj@yonsei.ac.kr}}}

\begin{strip}
\vspace*{-40pt}
\centering
\includegraphics[width=\textwidth]{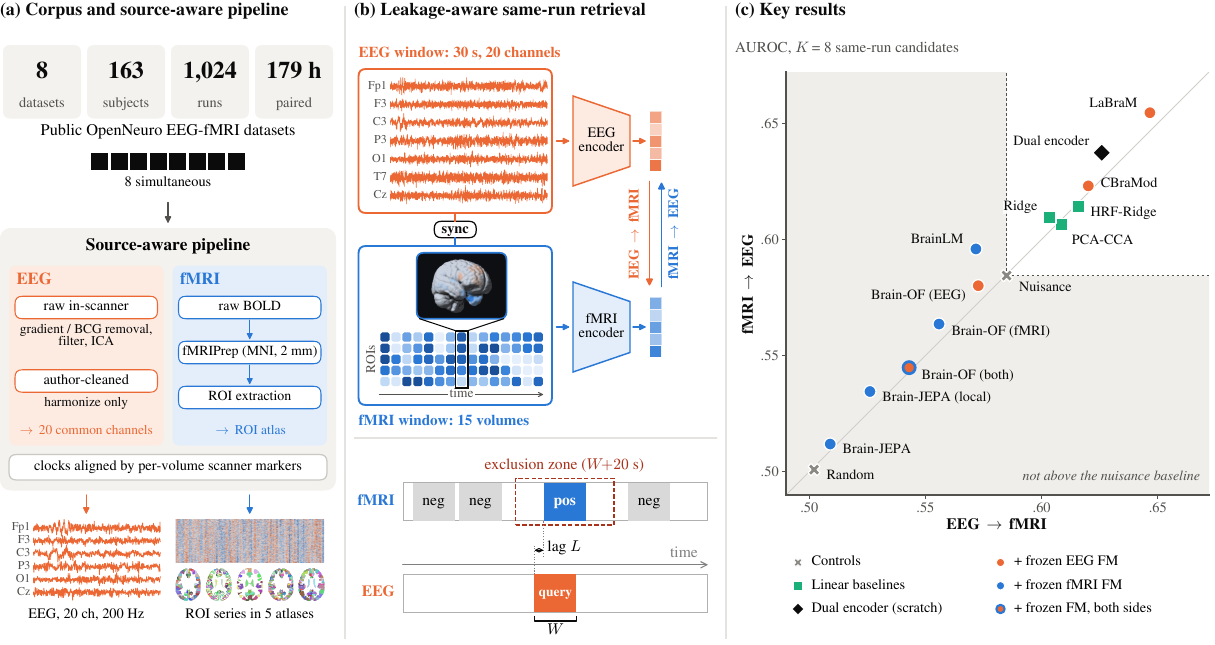}
\captionsetup{hypcap=false}
\captionof{figure}{\textbf{NeuroSync-Bench overview.} (a) Simultaneous public OpenNeuro EEG-fMRI datasets pass through one source-aware pipeline that cleans the EEG according to its provenance, extracts ROI series in the chosen atlas, and aligns the two clocks; the eight simultaneous datasets form the benchmark. (b) Same-run retrieval: an EEG window and the fMRI window that starts $L$ seconds later are embedded and ranked in both directions against other windows of the same run that lie outside an exclusion zone. (c) AUROC in the two directions for all models ($K{=}8$.)}
\captionsetup{hypcap=true}
\label{fig:overview}
\end{strip}

\begin{abstract}
EEG measures neural electrical activity at millisecond resolution but localizes it poorly, whereas fMRI localizes activity at millimeter scale across the whole brain but only through a hemodynamic response that unfolds over seconds. Simultaneous EEG-fMRI records both from the same brain at the same time, which makes it a natural testbed for multimodal brain representation learning. Public recordings exist, but they differ in file formats, artifact-correction state, timing conventions, and spatial products, and there is no shared protocol that tells whether a model has learned temporally specific cross-modal correspondence or is exploiting recording identity, slow shared state, or artifacts. We present NeuroSync-Bench. First, we curate 16 public OpenNeuro EEG-fMRI datasets and release, as code, one source-aware pipeline that goes from the public accessions to harmonized EEG and ROI time series in any chosen atlas; the eight simultaneous datasets (163 subjects, 1{,}024 runs, 179 hours) form the benchmark, which we process in five atlases. Second, we design a leakage-aware retrieval benchmark: bidirectional segment retrieval among non-overlapping candidates from the \emph{same run}, subject-wise five-fold cross-validation, subject-cluster bootstrap intervals, and controls that bound what shortcuts can contribute. Under this protocol, retrieval is clearly above chance but far from solved: a dual encoder trained from scratch reaches 0.62--0.63 AUROC (chance 0.50), linear baselines 0.60--0.61, and a baseline that sees only three nuisance summary signals already 0.585. Among five frozen foundation models, one EEG model improves on training from scratch (0.65); frozen fMRI and joint models fall below it, in part because their tokens summarize contexts longer than a retrieval window. Code, timing tables, and candidate definitions will be released.
\end{abstract}

\section{Introduction}
\label{sec:intro}

EEG and fMRI are complementary non-invasive measurements of human brain function. EEG measures scalp potentials with millisecond resolution but poor spatial specificity; fMRI measures the blood-oxygen-level-dependent (BOLD) signal with whole-brain coverage but is limited by the slow hemodynamic response. Recording both at once relates the two signals within the same brain state~\citep{ritter2006simultaneous,huster2012methods,warbrick2022simultaneous,ebrahimzadeh2022eegfmri}, and has motivated EEG-to-fMRI synthesis, cross-modal self-supervision, and foundation models that span both modalities~\citep{li2024neurobolt,wei2024mcsp,yao2024catd,yang2024neurobind,guo2026brainof}.

Two obstacles stand between public data and reliable conclusions. The first is \emph{data}. In-house simultaneous acquisition is costly, and public accessions are heterogeneous: some provide raw EEG that still contains scanner artifacts, others only author-cleaned signals; some provide raw BOLD, others preprocessed volumes; marker conventions for scanner timing differ in every dataset. Each study that reuses these data rebuilds its own preprocessing, usually for one or two datasets and one parcellation. The second is \emph{evaluation}. A model can match an EEG segment to its fMRI segment for reasons unrelated to neural coupling: the two segments share a subject, a session, and a run, and both carry slow drifts, head motion, and scanner artifacts. In-batch contrastive objectives reward exactly these cues, and details such as overlapping windows or subject-overlapping splits can inflate scores further.

We introduce NeuroSync-Bench to address both (\cref{fig:overview}).

\textbf{A curated corpus and a unified pipeline.} We curate 16 public OpenNeuro datasets that contain EEG and fMRI and, rather than redistributing them, provide one pipeline that rebuilds the corpus from the public accessions: download, metadata repair without touching measured data, fMRIPrep, artifact correction for EEG recorded in the scanner, and ROI extraction for any atlas given as a label image or a set of maps. The pipeline is \emph{source-aware}: recordings that the authors already cleaned are harmonized rather than cleaned twice. The eight datasets recorded simultaneously form the benchmark corpus; we process them in five atlases so that pretrained fMRI models can be evaluated on their native parcellation.

\textbf{A leakage-aware retrieval benchmark.} Given a 30\,s EEG window, a model must pick the simultaneously recorded fMRI window (shifted by a hemodynamic lag) among candidates from the \emph{same run}, and vice versa. Dataset, subject, session, and run are identical for all candidates, candidates never overlap, and an exclusion zone keeps autocorrelated neighbours away, so only time-varying information can separate them. Subjects are split five-fold into train, validation, and test, and every compared condition shares identical queries and candidates. Four controls indicate what a score means: a nuisance-only baseline, an out-of-range lag, a planted-signal test, and train-subject ranking.

\textbf{Findings.} Retrieval under same-run negatives is above chance for every method but modest: 0.60--0.61 AUROC for linear baselines and 0.62--0.63 for a dual encoder trained from scratch, against 0.585 for a baseline that sees only three nuisance summaries. Scores peak at an EEG lead of 4--6\,s, as expected from hemodynamic delay, and a contrastive model trained with standard in-batch negatives drops to 0.54--0.56. Frozen EEG foundation models are competitive (LaBraM~\citep{jiang2024labram} reaches 0.65), whereas frozen fMRI and joint EEG-fMRI foundation models fall below training from scratch under this short-window protocol.

Our contributions are:
\begin{itemize}
\item \textbf{Corpus and pipeline.} A single source-aware preprocessing pipeline that produces harmonized EEG and ROI time series in a user-chosen atlas for 16 public EEG-fMRI datasets, and a benchmark corpus of eight simultaneous datasets (163 subjects, 179 hours) in five atlases.
\item \textbf{Leakage-aware benchmark.} A same-run segment-retrieval protocol with non-overlapping candidates, three negative regimes, subject-wise five-fold train/validation/test splits, bootstrap intervals, and controls that separate delay-specific correspondence from shortcut sources.
\item \textbf{Reference results.} Linear baselines, a dual encoder, and five pretrained EEG, fMRI, and joint foundation models under one protocol, with a study of lag, window length, atlas, and training-negative design.
\end{itemize}

\section{Related Work}
\label{sec:related}

\paragraph{Simultaneous EEG-fMRI.}
Reviews stress both the value and the burden of simultaneous acquisition: EEG recorded in the scanner contains gradient and ballistocardiogram artifacts, and any analysis must handle synchronization, hemodynamic delay, and modality-specific noise~\citep{ritter2006simultaneous,bullock2021artifact,allen2000imagingartifact,niazy2005obs}. Classical work established reproducible couplings such as the negative relation between posterior alpha power and BOLD~\citep{goldman2002alpha,laufs2003alpha}, and linear fusion methods such as multi-set CCA~\citep{correa2010mcca}. We use the former as a model-free check of our timing and the latter as a baseline family.

\paragraph{Learning across EEG and fMRI.}
Recent models learn cross-modal mappings directly. NeuroBOLT synthesizes resting-state fMRI from EEG~\citep{li2024neurobolt}; CATD generates fMRI with condition-aligned diffusion~\citep{yao2024catd}; MCSP combines cross-domain and cross-modal self-supervision~\citep{wei2024mcsp}; NeuroBind aligns several neural modalities to a vision-language space~\citep{yang2024neurobind}; and Brain-OF pretrains a single backbone on fMRI, EEG, and MEG~\citep{guo2026brainof}. Single-modality foundation models are more mature: LaBraM~\citep{jiang2024labram} and CBraMod~\citep{wang2025cbramod} for EEG, BrainLM~\citep{caro2024brainlm} and Brain-JEPA~\citep{dong2024brainjepa} for fMRI. These works differ in data, supervision, and targets, and are typically evaluated on one or two datasets with their own splits. We evaluate the publicly released checkpoints under one protocol.

\paragraph{Benchmarks and leakage.}
Public reuse of neuroimaging data builds on BIDS~\citep{gorgolewski2016bids,pernet2019eegbids}, OpenNeuro~\citep{markiewicz2021openneuro}, and standardized pipelines such as fMRIPrep and MNE~\citep{esteban2019fmriprep,gramfort2013mne}. Benchmarks such as MOABB show the value of fixed datasets, pipelines, and evaluation rules for EEG decoding~\citep{jayaram2018moabb}. Small samples make cross-validation estimates uncertain~\citep{varoquaux2018crossvalidation}, and leakage between preprocessing, feature construction, and evaluation is a recurrent source of over-optimistic results~\citep{kapoor2023leakage}. Contrastive retrieval~\citep{oord2018cpc,radford2021clip} is particularly exposed, since any recording-level cue separates in-batch negatives. Our protocol removes recording-level cues by construction and measures what remains.

\section{Corpus and Preprocessing Pipeline}
\label{sec:data}

\subsection{Curation}
\label{sec:corpus}

We started from all OpenNeuro~\citep{markiewicz2021openneuro} accessions that list both EEG and fMRI, and audited 23 candidates at the level of individual runs: which modalities are present, whether files in raw locations are in fact raw, whether the montage covers a common channel set, whether spatial coverage supports ROI extraction, and what evidence links the EEG and fMRI clocks. Seven accessions are excluded (e.g., missing or invalid fMRI, a six-channel montage, TMS); reasons are listed in \cref{tab:app_excluded} so that they are not silently reused. The remaining 16 datasets are processed by the pipeline below. They fall into two roles. Eight \emph{simultaneous} datasets~\citep{openneuro_ds002158,openneuro_ds002336,openneuro_ds002725,openneuro_ds002739,openneuro_ds003768,openneuro_ds006033,openneuro_ds006040,openneuro_ds007216} have EEG recorded inside the scanner together with the BOLD runs and form the benchmark corpus (\cref{tab:datasets}). Eight \emph{weakly paired} datasets~\citep{openneuro_ds002814,openneuro_ds004196,openneuro_ds004718,openneuro_ds005345,openneuro_ds005795,openneuro_ds006576,openneuro_ds006945,openneuro_ds007181} contain EEG and fMRI of the same paradigm recorded separately, so that pairs exist at the level of the task but not of time; they are covered by the same pipeline (1{,}595 fMRI runs) but are not used as retrieval pairs.

\begin{table}[t]
\centering
\footnotesize
\setlength{\tabcolsep}{2.2pt}
\caption{\textbf{Corpus.} Subjects, runs, and hours after inclusion. \emph{Timing}: source of the per-volume clock; M = one marker per volume in the EEG (for \datasetid{ds006033}, placed by the authors' software), T = scanner TTL in the event file, S = stimulus clock (no volume marker available).}
\label{tab:datasets}
\begin{tabular}{@{}llrrrcc@{}}
\toprule
Dataset & Content & Subj. & Runs & Hours & TR (s) & Timing \\
\midrule
\datasetid{ds002158} & perceptual decision & 20 & 114 & 15.1 & 1.28 & M \\
\datasetid{ds002336} & neurofeedback & 10 & 48 & 4.5 & 2.0 & M \\
\datasetid{ds002725} & music & 21 & 102 & 20.8 & 2.0 & T \\
\datasetid{ds002739} & perceptual decision & 24 & 48 & 20.6 & 2.0 & S \\
\datasetid{ds003768} & rest, sleep & 33 & 250 & 57.0 & 2.1 & M \\
\datasetid{ds006033} & inner speech & 3 & 5 & 2.1 & 2.0 & M \\
\datasetid{ds006040} & attention, imagery, rest & 28 & 276 & 29.0 & 2.0 & M \\
\datasetid{ds007216} & attention, rest & 24 & 181 & 29.6 & 2.0 & M \\
\midrule
Total & & 163 & 1{,}024 & 178.8 & & \\
\bottomrule
\end{tabular}
\end{table}

A run of a simultaneous dataset enters the benchmark when (a) fMRI preprocessing and ROI extraction succeeded, (b) the corresponding EEG file exists, and (c) the number of scanner markers in the EEG agrees with the number of fMRI volumes within a tolerance (\cref{sec:clock}). This yields 1{,}024 runs from 163 subjects and 178.8 hours of paired signal.

\subsection{Source-aware pipeline}
\label{sec:pipeline}

The corpus is distributed as code: starting from the list of accessions, the pipeline downloads the public BIDS trees and writes model-ready arrays, so that the data are obtained from their original source. It is one package with a single configuration file; dataset-specific behaviour is declared as policy entries rather than separate scripts. Each accession is indexed at the level of runs, and BIDS~\citep{gorgolewski2016bids,pernet2019eegbids} errors that would stop standard tools are repaired in a copy, never in the measured data. The stages are summarized below (details in \cref{app:pipeline,app:eeg}).

\paragraph{fMRI.}
Raw BOLD is preprocessed with fMRIPrep~\citep{esteban2019fmriprep} to MNI space at 2\,mm. One dataset distributes only author-preprocessed BOLD without usable anatomy and is routed directly to ROI extraction.

\paragraph{EEG.}
Raw in-scanner EEG receives gradient-artifact subtraction~\citep{allen2000imagingartifact}, ballistocardiogram correction~\citep{niazy2005obs}, filtering, and ICA with automatic removal of cardiac and ocular components. Recordings that the authors released after their own artifact correction are only harmonized, and partially cleaned recordings skip the steps already applied; cleaning the same artifact twice distorts the signal, and treating cleaned data as raw would mix provenance states. All recordings are mapped to 20 channels of the 10--20 system shared by every dataset.

\paragraph{ROI extraction in any atlas.}
ROI time series are extracted from the stored preprocessed BOLD, with motion, high-pass, and white-matter/CSF confounds regressed out. The atlas is a parameter of the pipeline: any parcellation given as a label image or a set of probabilistic maps is resampled to the BOLD grid and extracted with one configuration entry, so that the corpus can be preprocessed for the atlas a model requires. We use five: Schaefer-400~\citep{schaefer2018localglobal} with 50 Tian subcortical ROIs~\citep{tian2020subcortex} (450 ROIs, default), the 424-ROI atlas of BrainLM~\citep{caro2024brainlm}, DiFuMo-64~\citep{dadi2020difumo}, Schaefer-1000, and Brainnetome-246~\citep{fan2016brainnetome}. They let each pretrained fMRI model receive its native parcellation and let us measure the effect of spatial resolution.

\subsection{Benchmark inputs and clock alignment}
\label{sec:clock}

\paragraph{Harmonized arrays.}
For the benchmark, EEG is converted to a common unit (public files differ by six orders of magnitude, which makes a jointly trained encoder collapse), re-referenced to the average of the 20 channels, band-passed at 0.5--45\,Hz, resampled to 200\,Hz, and divided by one robust scale per run. ROI series are high-pass filtered at 0.008\,Hz, interpolated to a common 2\,s grid, and z-scored per ROI within the run; ROIs outside the field of view are masked instead of discarding the run.

\paragraph{Clock alignment.}
Every fMRI volume is placed on the EEG clock from the scanner marker that is emitted once per volume, plus the mean slice-acquisition time, rather than from a single run offset. The marker differs across datasets and must be distinguished from other periodic events in the EEG; confusing the two shifts runs by tens of seconds (rules in \cref{app:timing}). We check the result without any learned model: if the clocks are right, posterior alpha power and BOLD must show their known anticorrelation~\citep{goldman2002alpha,laufs2003alpha} at a hemodynamically plausible delay. \Cref{fig:lagwindow}a shows this: the anticorrelation is most reliable across subjects at a 6--8\,s BOLD delay in six of the eight datasets ($|t|$ between 2.9 and 9.9). In the two others the marker count does not match the number of volumes and the offset is uncertain (\cref{sec:limitations}).

\section{Leakage-Aware Retrieval Benchmark}
\label{sec:protocol}

A retrieval score is meaningful only if the positive cannot be identified by anything other than the temporal content of the two signals. \Cref{tab:leakage} lists the shortcut sources we consider and how each is removed by construction or measured by a control.

\begin{table}[t]
\centering
\footnotesize
\setlength{\tabcolsep}{3pt}
\caption{\textbf{Shortcut sources and how the benchmark handles them.} The upper block is reduced by construction; the lower block cannot be removed and is measured.}
\label{tab:leakage}
\begin{tabularx}{\linewidth}{@{}L{0.43\linewidth}Y@{}}
\toprule
Shortcut source & Handling \\
\midrule
Dataset, subject, session, run identity & All candidates come from the query's own run \\
Overlap and autocorrelation of neighbouring windows & Exclusion zone of $W{+}20$\,s; negatives do not overlap each other \\
Subject seen in training & Subject-wise folds; separate validation fold for model selection \\
Position within the run & The EEG side sees only its window, never run-level context \\
Run-level statistics & Standardization is identical for all candidates of a query \\
Comparison on different items & Folds and candidates are fixed and shared by all conditions \\
\midrule
Motion, arousal, artifact shared by both signals & Nuisance baseline \\
Slow shared state without delay structure & Out-of-range lag ($L{=}30$\,s) \\
Identity cues in easier settings & Same-subject and same-dataset regimes reported next to same-run \\
Pipeline unable to find a true signal & Planted-signal test; train-subject ranking \\
\bottomrule
\end{tabularx}
\end{table}

\subsection{Task}
\label{sec:task}

A window is identified by a run and a grid position. Its fMRI part covers $[s, s+W)$ on the EEG clock and its EEG part covers $[s-L, s-L+W)$: both have the same length $W$, and the EEG leads by the lag $L$ (\cref{fig:overview}b). A model maps each part to a vector; the score of a pair is the cosine similarity. In EEG$\rightarrow$fMRI retrieval (\etof) the EEG part of a query window is scored against the fMRI parts of $K$ candidate windows, exactly one of which is the query window itself; fMRI$\rightarrow$EEG (\ftoe) swaps the roles and uses the same candidates. The default setting is $W{=}30$\,s, $L{=}6$\,s, $K{=}8$.

\subsection{Candidates}
\label{sec:candidates}

Queries are taken every $W/2$ seconds from the runs of test subjects. Negatives follow one of three regimes.
\textbf{Same run} (primary): other windows of the same run. Dataset, subject, session, task, and run are shared, so only temporal content can discriminate.
\textbf{Same subject}: windows from other runs of the same subject; run-specific properties may now help.
\textbf{Same dataset}: windows from other test subjects of the same dataset; subject-specific properties may help.
Comparing regimes shows how much apparent performance is added by recording identity.

Two rules prevent temporal shortcuts. First, negatives must start at least $W{+}20$\,s away from the query (the \emph{exclusion zone}), which removes overlapping and strongly autocorrelated neighbours. Second, negatives do not overlap each other. Candidate sets are nested: $K{=}2$ and $K{=}4$ use the first one and three negatives of the $K{=}8$ list, so results at different $K$ differ only in difficulty. We use $K{=}8$ because larger sets cannot be filled with non-overlapping 30\,s windows in the shorter runs; a query that lacks $K{-}1$ valid negatives is dropped for that $K$. The default setting yields about 38{,}600 queries per direction.

\subsection{Train/validation/test splits and metrics}
\label{sec:metrics}

Subjects are partitioned into five folds within each dataset. In experiment $f$, the subjects of fold $f$ form the \emph{test} set, those of the next fold the \emph{validation} set used for model selection and early stopping, and the remaining three folds the \emph{training} set. No subject appears in two sets of the same experiment, and over the five experiments every subject is tested exactly once. Folds and candidates are generated deterministically from fixed seeds that are independent of the training seed. As a consequence, all models, atlases, foundation models, and training variants at the default $(W,L)$ are evaluated on \emph{identical} queries and candidates.

For a query with positive score $p$ and negative scores $n_1,\dots,n_{K-1}$ we report Recall@1 (R@1) and
\begin{equation}
\mathrm{AUROC} = \frac{1}{K-1}\sum_{k=1}^{K-1}\Big(\mathbf{1}[p>n_k]+\tfrac12\,\mathbf{1}[p=n_k]\Big),
\end{equation}
the fraction of negatives ranked below the positive. AUROC has chance level 0.5 for any $K$, which makes it comparable across $K$, regimes, and window lengths; chance R@1 is $1/K$. Queries of all folds are pooled, averaged within each dataset, and the eight dataset means are averaged with equal weight, so that large datasets do not dominate. Confidence intervals are 95\% percentile intervals from a subject-cluster bootstrap~\citep{efron1993bootstrap}: within each dataset, subjects are resampled with replacement together with all their queries (1{,}000 resamples). These intervals condition on the trained models; training variability is reported separately from three seeds.

\begin{figure*}[t]
\centering
\includegraphics[width=\linewidth]{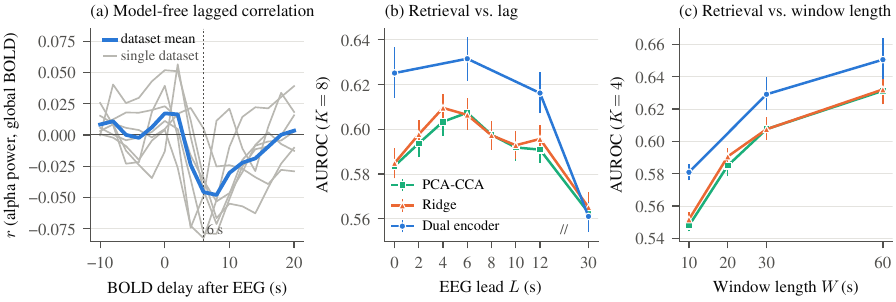}
\caption{\textbf{Timing validation and temporal design.} (a) Correlation between posterior alpha power and global BOLD as a function of the BOLD delay, for seven datasets (gray) and their mean (blue); the eighth dataset has three subjects and is omitted. (b) Same-run retrieval as a function of the EEG lead $L$ ($W{=}30$\,s). (c) Retrieval as a function of window length ($L{=}6$\,s, $K{=}4$ so that all window lengths can be evaluated). Error bars: 95\% subject-bootstrap intervals; AUROC is averaged over the two directions.}
\label{fig:lagwindow}
\end{figure*}

\subsection{Controls}
\label{sec:controls}

\paragraph{Nuisance baseline.}
A ridge model that sees only the channel-averaged broadband EEG power on one side and, on the other, the global mean BOLD signal and its frame-to-frame change (a DVARS-like quantity). These summaries carry no region-specific information and are strongly affected by motion, arousal, and artifact. The baseline quantifies the retrieval that such global summaries achieve; exceeding it does not by itself establish neural specificity.

\paragraph{Out-of-range lag.}
Setting $L{=}30$\,s places the EEG window largely outside the hemodynamic response. What remains above chance is correspondence that is not specific to hemodynamic delay.

\paragraph{Planted signal.}
We add a synthetic latent to both modalities with a known relation: a slow random process modulates EEG amplitude, and its convolution with a double-gamma hemodynamic response~\citep{glover1999deconvolution} is added to 10\% of the ROIs. A pipeline that cannot retrieve this signal on held-out subjects would be uninformative when it reports low scores on real data.

\paragraph{Train-subject ranking.}
We evaluate the same retrieval on training subjects. A gap between training and test subjects separates failure to fit from failure to generalize across subjects.

\section{Models}
\label{sec:models}

\paragraph{Linear baselines.}
EEG features are log band power in five bands and 20 channels, z-scored within the run and averaged in three time bins(10s each) per window; fMRI features are ROI values in the same bins. \emph{PCA-CCA} reduces both sides with PCA and applies regularized CCA. \emph{Ridge} predicts the principal components of one modality from the other and scores candidates against the prediction. \emph{HRF-Ridge} convolves band power with the same double-gamma response and uses $L{=}0$. Hyperparameters are chosen on the validation fold.

\paragraph{Dual encoder.}
A raw-waveform EEG encoder (two strided convolutions to 10 tokens per second, four Transformer layers) and an ROI-sequence fMRI encoder (one token per volume, two Transformer layers) each produce a 128-d embedding (3.0M parameters in total). The EEG window is standardized per channel. Training uses a symmetric InfoNCE loss~\citep{oord2018cpc,radford2021clip} with two changes that match training to evaluation. First, a batch consists of 24 runs with 12 windows each, so that same-run negatives are present. Second, a mask restricts each anchor's negatives to windows of the same run outside the exclusion zone; windows inside the zone are neither positives nor negatives. We compare this \emph{in-run} design with standard in-batch negatives in \cref{sec:ablations}.

\begin{table*}[t]
\centering
\footnotesize
\setlength{\tabcolsep}{4.5pt}
\caption{\textbf{Same-run retrieval} ($W{=}30$\,s, $L{=}6$\,s, $K{=}8$; chance AUROC 0.500, R@1 0.125). Dataset-macro average over 163 test subjects with 95\% subject-bootstrap intervals (seed 97). \emph{3 seeds}: mean AUROC over three training seeds, both directions (\etof\,/\,\ftoe); seed standard deviations are at most 0.005. ``raw'' denotes an encoder trained from scratch on that modality. Rows with the same atlas share identical queries and candidates.}
\label{tab:main}
\begin{tabular}{@{}lllccccc@{}}
\toprule
& & & \multicolumn{2}{c}{EEG$\rightarrow$fMRI} & \multicolumn{2}{c}{fMRI$\rightarrow$EEG} & 3 seeds \\
\cmidrule(lr){4-5}\cmidrule(lr){6-7}\cmidrule(l){8-8}
Model & EEG input & fMRI input (atlas) & AUROC & R@1 & AUROC & R@1 & AUROC \\
\midrule
Random & -- & -- & .502 \ci{.498}{.507} & .126 & .501 \ci{.496}{.507} & .128 & -- \\
Nuisance baseline & broadband power & global, DVARS & .585 \ci{.575}{.597} & .192 & .584 \ci{.575}{.595} & .192 & -- \\
PCA-CCA & band power & ROI (S400+T50) & .609 \ci{.603}{.615} & .221 & .606 \ci{.600}{.612} & .217 & -- \\
Ridge & band power & ROI (S400+T50) & .604 \ci{.597}{.611} & .210 & .609 \ci{.602}{.617} & .220 & -- \\
HRF-Ridge ($L{=}0$) & band power $\ast$ HRF & ROI (S400+T50) & .616 \ci{.609}{.622} & .226 & .614 \ci{.606}{.620} & .226 & -- \\
\midrule
Dual encoder & raw & raw (S400+T50) & \underline{.626} \ci{.616}{.636} & \underline{.235} & \underline{.637} \ci{.627}{.647} & \underline{.244} & .620\,/\,.633 \\
\quad + CBraMod & frozen FM & raw (S400+T50) & .620 \ci{.610}{.630} & .233 & .623 \ci{.613}{.633} & .234 & \underline{.622}\,/\,.625 \\
\quad + LaBraM & frozen FM & raw (S400+T50) & \textbf{.647} \ci{.637}{.656} & \textbf{.252} & \textbf{.654} \ci{.644}{.665} & \textbf{.270} & \textbf{.647}\,/\,\textbf{.658} \\
\quad + Brain-OF (EEG) & frozen FM & raw (S400+T50) & .573 \ci{.566}{.580} & .182 & .580 \ci{.573}{.588} & .187 & .575\,/\,.581 \\
\quad + Brain-JEPA & raw & frozen FM (S400+T50) & .509 \ci{.505}{.514} & .134 & .512 \ci{.507}{.517} & .136 & -- \\
\quad + Brain-JEPA, local & raw & frozen FM (S400+T50) & .526 \ci{.522}{.531} & .143 & .535 \ci{.530}{.538} & .153 & .528\,/\,.539 \\
\midrule
Dual encoder & raw & raw (A424) & .616 \ci{.608}{.626} & .221 & .630 \ci{.621}{.640} & .231 & .614\,/\,.627 \\
\quad + BrainLM & raw & frozen FM (A424) & .572 \ci{.564}{.580} & .192 & .596 \ci{.587}{.605} & .207 & .568\,/\,.591 \\
\midrule
Dual encoder & raw & raw (BN246) & .622 \ci{.613}{.630} & .233 & .634 \ci{.624}{.643} & .243 & .621\,/\,\underline{.634} \\
\quad + Brain-OF (fMRI) & raw & frozen FM (BN246) & .556 \ci{.549}{.563} & .175 & .564 \ci{.557}{.572} & .179 & .559\,/\,.569 \\
\quad + Brain-OF (both) & frozen FM & frozen FM (BN246) & .543 \ci{.536}{.550} & .162 & .545 \ci{.540}{.550} & .161 & .546\,/\,.547 \\
\bottomrule
\end{tabular}
\end{table*}

\paragraph{Foundation models.}
We test whether pretrained representations already carry the information needed for this task. Each backbone is frozen, its token sequence is cached, and the corresponding side of the dual encoder is replaced by a Transformer head of the same form as the fMRI encoder; the other side and the training procedure are unchanged. On the EEG side we use CBraMod~\citep{wang2025cbramod}, LaBraM~\citep{jiang2024labram}, and the EEG path of Brain-OF~\citep{guo2026brainof}; on the fMRI side BrainLM~\citep{caro2024brainlm}, Brain-JEPA~\citep{dong2024brainjepa}, and the fMRI path of Brain-OF. Each fMRI model receives its native atlas.

fMRI models take inputs of 64--200 time points (128--400\,s on our grid), much longer than a retrieval window. We therefore feed a context of the native length around each grid position and keep only the token of the temporal patch that starts at that position. The EEG side never receives more than the window itself: if both sides saw the whole run, the task could be solved by locating the window within the run. Input conventions for all models are given in \cref{tab:app_fm}.

\section{Results}
\label{sec:results}

\subsection{Main results}
\label{sec:main_results}

\Cref{tab:main} reports the primary setting; per-dataset results are in \cref{tab:app_perds}. In all tables, bold marks the best and underline the second-best result. Two observations stand out.

\emph{Retrieval is above chance but modest.} Every model exceeds chance with intervals that exclude 0.5, yet the best model ranks the positive above a same-run negative only 65\% of the time. The dual encoder (0.626/0.637) improves on PCA-CCA and Ridge by about two points; its \etof\ margin over HRF-Ridge (0.616) is within the spread of three seeds (0.616--0.626).

\emph{Much of the score can be reached without region-specific information.} The nuisance baseline, which sees three summary signals per time bin, reaches 0.585; its margin over chance is about two thirds of the dual encoder's. Scores should therefore be read against this baseline rather than against 0.5.

\subsection{Controls}
\label{sec:control_results}

\begin{table}[t]
\centering
\footnotesize
\setlength{\tabcolsep}{4pt}
\caption{\textbf{Controls} (AUROC, mean of both directions, $K{=}8$). \emph{Train subj.}: same-run retrieval on training subjects.}
\label{tab:controls}
\begin{tabular}{@{}lccc@{}}
\toprule
Condition & PCA-CCA & Ridge & Dual enc. \\
\midrule
Default ($L{=}6$\,s) & \underline{.607} & .606 & \textbf{.632} \\
Out-of-range lag ($L{=}30$\,s) & .563 & .565 & .561 \\
Planted signal & -- & \underline{.874} & \textbf{.974} \\
Train subj.\ (default) & .649 & \underline{.715} & \textbf{.822} \\
Train subj.\ (planted) & -- & \underline{.887} & \textbf{.994} \\
\bottomrule
\end{tabular}
\end{table}

\Cref{tab:controls} summarizes the controls. With a 30\,s lead the EEG window ends where the fMRI window begins, so only its last seconds can still drive the measured BOLD response; models are retrained at this lag. All fall to 0.56, which is above chance: about half of the dual encoder's margin survives when most of the hemodynamic coupling is removed, and thus mainly reflects slowly varying shared state. The decrease from $L{=}6$\,s and $L{=}30$\,s is consistent with a contribution from delay-sensitive cross-modal information, but does not isolate neural coupling from residual artifacts or slow shared-state effects.

The planted signal is recovered on held-out subjects at 0.87 (Ridge) and 0.97 (dual encoder), so the training, splits, and metrics do not prevent a real shared signal from being found. On training subjects, whose windows were seen during training, the dual encoder reaches 0.82 and Ridge 0.72, against 0.63 and 0.61 on test subjects. The models can thus fit the training data, but what they fit does not carry over to new subjects. This comparison does not separate memorized windows from subject-specific structure, which would require held-out runs of training subjects.

\subsection{Lag and window length}
\label{sec:lag_window}

\Cref{fig:lagwindow}b shows retrieval as a function of the EEG lead. The linear baselines peak at 4--6\,s and decline on both sides; the dual encoder is highest at 6\,s among the tested values, with a margin over 0\,s that is within seed variation (\cref{tab:app_seeds}). The location of the peak is close to the model-free curve in \cref{fig:lagwindow}a, which was obtained without any training. The curve is shallow between 0 and 12\,s because a 30\,s window still overlaps the delayed response at all of these lags.

Longer windows are easier (\cref{fig:lagwindow}c): AUROC of the dual encoder rises from 0.58 at 10\,s to 0.65 at 60\,s, and the linear baselines follow the same trend. Window length thus trades temporal resolution against signal-to-noise ratio, and results at different lengths must not be compared directly. The 30\,s default leaves enough non-overlapping candidates in all datasets.

\subsection{Negatives, input normalization, and atlas}
\label{sec:ablations}

\begin{table}[t]
\centering
\footnotesize
\setlength{\tabcolsep}{4pt}
\caption{\textbf{Design choices for the dual encoder} (same-run AUROC, $K{=}8$; seed 97, and the mean of three seeds for \etof/\ftoe). All rows use identical queries and candidates except for last block. The last block evaluates the default model under the other negative regimes. $^\dagger$The same-dataset regime needs several test subjects per fold and therefore excludes the three-subject dataset; the matched same-run value is given for comparison.}
\label{tab:ablation}
\begin{tabular}{@{}lccc@{}}
\toprule
Variant & \etof & \ftoe & 3 seeds \\
\midrule
Default (in-run neg., window norm.) & \textbf{.626} & \textbf{.637} & \underline{.620}/\underline{.633} \\
\midrule
\multicolumn{4}{@{}l}{\emph{Training negatives}} \\
\quad All batch items, exclusion mask & .536 & .546 & .537/.549 \\
\quad All batch items, no mask (standard) & .542 & .556 & .547/.559 \\
\multicolumn{4}{@{}l}{\emph{EEG input}} \\
\quad No per-window standardization & .616 & .629 & .619/.632 \\
\multicolumn{4}{@{}l}{\emph{fMRI atlas}} \\
\quad A424 & .616 & .630 & .614/.627 \\
\quad DiFuMo-64 & .616 & .631 & .618/.631 \\
\quad Brainnetome-246 & \underline{.622} & \underline{.634} & \textbf{.621}/\textbf{.634} \\
\quad Schaefer-1000 & .618 & .629 & .616/.627 \\
\midrule
\multicolumn{4}{@{}l}{\emph{Evaluation regime (default model)}} \\
\quad Same subject, other runs & .630 & .637 & .623/.632 \\
\quad Same dataset, other subjects$^\dagger$ & .653 & .659 & .649/.656 \\
\quad Same run, same seven datasets$^\dagger$ & .645 & .657 & .639/.653 \\
\bottomrule
\end{tabular}
\end{table}

\paragraph{Training negatives decide the outcome.}
With standard in-batch negatives the dual encoder drops from 0.63 to 0.54--0.56 (\cref{tab:ablation}), below the linear baselines. A plausible reason is that, when negatives come from other runs and subjects, the loss can be reduced by learning which EEG recording belongs to which fMRI recording. This pairing is arbitrary for each subject and cannot transfer to unseen subjects under any regime; consistently, the in-batch model is also low against negatives from other subjects of the same dataset (0.55--0.57). Restricting negatives to the same run is the single most important design choice we found, and it explains why a conventionally trained contrastive model can look uninformative on this task.

\paragraph{Atlas has little effect.}
From 64 to 1{,}000 ROIs, the three-seed mean stays within 0.614--0.621 (\etof), a range comparable to seed variation. Current models do not benefit from a finer parcellation.

\paragraph{Easier regimes add little.}
Against negatives from other runs of the same subject the default model (seed 97) scores 0.630/0.637, and against other subjects of the same dataset 0.653/0.659; the latter is computed on seven datasets, on which same-run retrieval gives 0.645/0.657. Recording identity therefore adds at most one point for a model trained with in-run negatives. We still recommend reporting all three regimes, since a method that benefits from identity would show a larger gap.

\subsection{Foundation models}
\label{sec:fm_results}

\paragraph{EEG.}
Replacing the raw EEG encoder by frozen LaBraM features improves retrieval to 0.647/0.658 over three seeds, with seed ranges that do not overlap those of the scratch model. CBraMod matches training from scratch, and the EEG path of Brain-OF is clearly lower (0.575). Features of a general-purpose EEG model can thus substitute for, and in one case improve on, an encoder trained from scratch on in-domain data.

\paragraph{fMRI and joint models.}
All frozen fMRI features are worse than an ROI encoder trained from scratch on the same atlas: BrainLM 0.568 vs.\ 0.614, Brain-OF 0.559 vs.\ 0.621, and Brain-JEPA 0.509 vs.\ 0.620. Using the jointly pretrained Brain-OF on both sides gives the lowest score of that family (0.546): with frozen features, joint pretraining on unpaired EEG and fMRI does not by itself provide alignment at the segment level.

\paragraph{Why frozen fMRI features fall short.}
Two properties of these models work against a window-level task. The first is \emph{granularity}: Brain-JEPA and BrainLM embed temporal patches of 32\,s and Brain-OF pools its whole context, so a 30\,s window is represented by a single token, whereas the scratch encoder sees 15 volumes and the EEG models provide 15--30 tokens per window. The second is \emph{temporal locality}: a linear read-out shows that a Brain-JEPA token predicts the ROI signal of its own patch ($R^2{=}0.81$) no better than that of patches 32--64\,s away (0.73--0.86); it summarizes the whole 320\,s context and can hardly separate windows 50\,s apart. When only the target patch is visible to the encoder (``local'' in \cref{tab:main}), the read-out becomes local and retrieval rises from 0.509 to 0.528. BrainLM tokens are local and still below the scratch encoder, so context mixing is not the only cause; sampling interval and normalization also differ from pretraining (\cref{app:fm}). These results describe frozen, off-the-shelf features under a short-window protocol, not the capacity of the models; fine-tuning or window-level tokens may change the picture.

\subsection{Downstream decoding}
\label{sec:downstream}

Retrieval asks for fine-grained temporal correspondence. As a complementary check that the derivatives carry task information, we classify run-level task labels in the five datasets that provide them, from the same 30\,s windows and the same folds (\cref{tab:app_downstream}). All tasks are decodable above chance. The fMRI encoder is the strongest model in four of five tasks, reaching 0.55 on a six-way task and 0.95 on a binary one, and EEG is best for music conditions. The fusion model, which concatenates the two encoders without any cross-modal pretraining, never exceeds the better single-modality encoder, and concatenating features gives at most small gains. Since all windows of a run share one label, these scores partly reflect run-level differences rather than moment-to-moment state (\cref{app:results} gives an audit); we therefore report them as evidence of utility, not of cross-modal alignment.

\section{Limitations}
\label{sec:limitations}

\emph{Timing.} In \datasetid{ds002725} and \datasetid{ds006033} the number of volume markers does not match the number of volumes. Both are kept with a documented rule, and their offsets may be wrong by several seconds to 20\,s; excluding them does not change our conclusions (\cref{tab:app_subsets}).
\emph{Residual artifact.} In three datasets the gradient-artifact template was built from markers whose period does not match TR, and power at multiples of $1/\mathrm{TR}$ remains above neighbouring frequencies (\cref{app:eeg}); such residue may contribute to the nuisance baseline.
\emph{Scope.} Inputs are 20 EEG channels and ROI-level fMRI on a 2\,s grid. Foundation models are evaluated frozen, with inputs that differ from their pretraining in sampling interval and normalization; fine-tuning could change their ranking. Hyperparameters are shared across conditions rather than tuned for each, and no signal-quality filter is applied beyond the inclusion criteria.

\section{Conclusion}
\label{sec:conclusion}

NeuroSync-Bench provides a curated corpus with a single pipeline from public EEG-fMRI accessions to model-ready arrays in any atlas, and a retrieval benchmark that turns segment-level EEG-fMRI correspondence into a measurable quantity: candidates share everything but time, clock alignment is checked without a model, and controls indicate what a score means. Under these conditions, current methods retrieve the simultaneous segment clearly above chance, at the hemodynamically expected lag, but only a few points above a nuisance baseline, and what they fit on training subjects does not carry over to new ones. Frozen EEG features help; frozen fMRI and joint features do not under this short-window protocol, possibly because a window is represented by a single token. We hope the benchmark gives future cross-modal models a common, controlled test of segment-level EEG-fMRI correspondence.

\section*{LLM Usage Statement}
We used LLM-based tools as assistants in the writing and in parts of the coding of this work.
\textbf{Writing.} Claude (Anthropic) assisted in drafting and editing the text of the paper and its appendix, including grammar and wording.
\textbf{Figures.} Claude assisted with the plotting code of the figures, which show the authors' data and results; no image-generation model was used.
\textbf{Code.} Most of the preprocessing code was written with the assistance of Codex (OpenAI). The benchmark, analysis, and evaluation code was developed by the authors with the assistance of Claude.
\textbf{Research.} The research question, the benchmark design, the preprocessing design, and the experiments were developed by the authors, with the assistance of LLMs in settling details of the design and of the experimental setup.
The authors reviewed all text, code, and results produced with these tools and take full responsibility for the content of the paper.

{
    \small
    \bibliographystyle{ieeenat_fullname}
    \bibliography{main}
}

\clearpage
\appendix
\renewcommand{\topfraction}{0.92}\renewcommand{\dbltopfraction}{0.92}\renewcommand{\bottomfraction}{0.6}
\renewcommand{\textfraction}{0.05}\renewcommand{\floatpagefraction}{0.85}\renewcommand{\dblfloatpagefraction}{0.85}
\setcounter{topnumber}{4}\setcounter{dbltopnumber}{3}\setcounter{bottomnumber}{2}\setcounter{totalnumber}{6}
\raggedbottom
\makeatletter
\setlength{\@fptop}{0pt}\setlength{\@fpsep}{16pt plus 2pt}\setlength{\@fpbot}{0pt plus 1fil}
\setlength{\@dblfptop}{0pt}\setlength{\@dblfpsep}{16pt plus 2pt}\setlength{\@dblfpbot}{0pt plus 1fil}
\makeatother
\twocolumn[\centering\Large\textbf{Appendix}\vspace{1.0em}]

\section{Corpus}
\label{app:corpus}
\paragraph{Scope of the audit.}
The 23 audited accessions are the 16 of \cref{tab:app_corpus} and the seven of \cref{tab:app_excluded}: ten in which EEG was recorded during the BOLD runs and thirteen in which EEG and fMRI of the same paradigm were recorded separately. They were collected from the OpenNeuro catalogue as accessions whose modality metadata list EEG together with MRI, or whose title or description names an EEG-fMRI recording (two of the simultaneous accessions are indexed as MRI only). The snapshot of each processed dataset is listed in \cref{tab:app_corpus}, and the access dates are given in the references. The audit is not exhaustive: accessions whose EEG is neither indexed nor named in this way, and datasets hosted outside OpenNeuro, are not covered. Two examples of simultaneous recordings outside the audit are the oddball dataset \datasetid{ds000116} (17 subjects), which OpenNeuro indexes as MRI only and whose EEG is distributed as MATLAB files outside the BIDS tree, and the NATVIEW naturalistic-viewing dataset (22 participants), which is hosted by FCP-INDI.

\paragraph{Processed datasets.}
\Cref{tab:app_corpus} lists the 16 processed datasets with the OpenNeuro snapshot that was processed, the state of the distributed data, the branch taken by the pipeline, and the number of processed recordings. Each dataset is cited by its versioned record and, where its description asks for an article to be cited or a data descriptor has been published, by that article. All 16 state the CC0 licence in their dataset description.

\begin{table*}[t]
\centering
\footnotesize
\setlength{\tabcolsep}{3.5pt}
\caption{\textbf{Processed datasets.} \emph{Version}: OpenNeuro snapshot that was processed. \emph{EEG branch}: full = gradient-artifact, ballistocardiogram, and ICA cleaning; harmonize = authors' cleaning kept, no additional artifact correction; partial = authors' pulse-artifact correction kept, remaining steps applied. \emph{fMRI branch}: fMRIPrep, or direct ROI extraction from author-preprocessed volumes. \emph{EEG rec.}: EEG recordings processed (they are not always paired one-to-one with fMRI runs). \emph{ROI runs}: fMRI runs with all five atlases. \emph{Ref.}: dataset record and associated article. Content of the weakly paired datasets is summarized from their titles.}
\label{tab:app_corpus}
\begin{tabularx}{\linewidth}{@{}lllYlllrrl@{}}
\toprule
Dataset & Version & Role & Content & Distributed EEG & EEG branch & fMRI branch & EEG rec. & ROI runs & Ref. \\
\midrule
\datasetid{ds002158} & 1.0.2 & simultaneous & perceptual decision & raw & full & fMRIPrep & 117 & 136 & \citep{openneuro_ds002158,pereira2020confidence} \\
\datasetid{ds002336} & 2.0.2 & simultaneous & neurofeedback & raw & full & fMRIPrep & 53 & 55 & \citep{openneuro_ds002336,lioi2020neurofeedback} \\
\datasetid{ds002725} & 1.0.0 & simultaneous & music & artifact-corrected & harmonize & fMRIPrep & 105 & 104 & \citep{openneuro_ds002725,daly2020neural} \\
\datasetid{ds002739} & 1.0.0 & simultaneous & perceptual decision & preprocessed & harmonize & direct & 48 & 48 & \citep{openneuro_ds002739,gherman2018vmpfc} \\
\datasetid{ds003768} & 1.0.0 & simultaneous & rest, sleep & raw & full & fMRIPrep & 254 & 255 & \citep{openneuro_ds003768,gu2022orderly,gu2023sleep} \\
\datasetid{ds006033} & 1.0.1 & simultaneous & inner speech & pulse artifact removed & partial & fMRIPrep & 5 & 6 & \citep{openneuro_ds006033} \\
\datasetid{ds006040} & 1.0.2 & simultaneous & attention, imagery, rest & raw & full & fMRIPrep & 388 & 280 & \citep{openneuro_ds006040,cha2026gradcpt} \\
\datasetid{ds007216} & 1.0.0 & simultaneous & attention, rest & raw & full & fMRIPrep & 185 & 187 & \citep{openneuro_ds007216,shareeftrudeau2026multisession} \\
\midrule
\datasetid{ds002814} & 1.3.0 & weakly paired & visual object categories & raw & full & fMRIPrep & 160 & 160 & \citep{openneuro_ds002814} \\
\datasetid{ds004196} & 1.0.12 & weakly paired & inner speech & raw & full & fMRIPrep & 4 & 7 & \citep{openneuro_ds004196,liwicki2023bimodal} \\
\datasetid{ds004718} & 1.1.2 & weakly paired & story listening & raw & full & fMRIPrep & 43 & 250 & \citep{openneuro_ds004718} \\
\datasetid{ds005345} & 1.0.1 & weakly paired & multi-talker story listening & raw & full & fMRIPrep & 26 & 130 & \citep{openneuro_ds005345} \\
\datasetid{ds005795} & 1.0.0 & weakly paired & category learning, rest & artifact-corrected & harmonize & fMRIPrep & 39 & 39 & \citep{openneuro_ds005795} \\
\datasetid{ds006576} & 1.0.3 & weakly paired & memory, sleep & raw & full & fMRIPrep & 56 & 952 & \citep{openneuro_ds006576,mcdevitt2026rem} \\
\datasetid{ds006945} & 1.2.1 & weakly paired & viewing a walking avatar & raw & full & fMRIPrep & 14 & 6 & \citep{openneuro_ds006945,sarkar2026exoskeleton} \\
\datasetid{ds007181} & 1.0.1 & weakly paired & rest, sleep & raw & full & fMRIPrep & 59 & 51 & \citep{openneuro_ds007181} \\
\bottomrule
\end{tabularx}
\end{table*}

\paragraph{The eight simultaneous datasets.}
\Cref{tab:app_cards} adds the tasks, scanners, and run lengths behind \cref{tab:datasets}. The median run lasts 6--10\,min in five datasets, 15\,min in one, and 26--30\,min in two, which matters for the number of non-overlapping candidates (\cref{app:protocol}).

\begin{table*}[t]
\centering
\footnotesize
\setlength{\tabcolsep}{4pt}
\caption{\textbf{Simultaneous datasets in detail} (benchmark runs only). Tasks are the BIDS task labels with the number of runs. Scanner and EEG channel count are those stated in the BIDS sidecars (-- = not stated). \emph{Sess.}: session labels. \emph{Run length}: duration of the ROI series, median and range.}
\label{tab:app_cards}
\begin{tabularx}{\linewidth}{@{}lYlcccl@{}}
\toprule
Dataset & Tasks (runs) & Scanner & TR (s) & EEG ch. & Sess. & Run length (min) \\
\midrule
\datasetid{ds002158} & main (114) & Siemens Prisma, 3\,T & 1.28 & -- & 1 & 8.0 [7.9--8.0] \\
\datasetid{ds002336} & eegNF (9), eegfmriNF (9), motorloc (9), fmriNF (7), MIpre (7), MIpost (7) & Siemens Verio, 3\,T & 2.0 & -- & -- & 6.9 [1.8--7.0] \\
\datasetid{ds002725} & classicalMusic (21), genMusic01--03 (19, 21, 21), washout (20) & -- & 2.0 & 30 & -- & 9.2 [1.1--31.2] \\
\datasetid{ds002739} & main (48) & -- & 2.0 & -- & -- & 25.7 \\
\datasetid{ds003768} & sleep (184), rest (66) & Siemens Prisma fit, 3\,T & 2.1 & 30 & -- & 15.0 [10.0--15.0] \\
\datasetid{ds006033} & innerspeech (5) & GE SIGNA Premier, 3\,T & 2.0 & 64 & 2 & 29.6 [17.6--29.6] \\
\datasetid{ds006040} & GRAD (84), IMAG (56), IMGRAD (54), EO (28), EC (27), CB (27) & Siemens Prisma, 3\,T & 2.0 & 63 & -- & 6.3 [6.1--6.4] \\
\datasetid{ds007216} & ExperienceSampling (137), GradCPT (44) & Siemens Prisma, 3\,T & 2.0 & 31 & 2 & 9.8 [8.0--13.5] \\
\bottomrule
\end{tabularx}
\end{table*}

\paragraph{Excluded accessions.}
\Cref{tab:app_excluded} gives the reason for each of the seven excluded accessions. Two of them are simultaneous recordings, so that eight of ten simultaneous candidates enter the benchmark.

\begin{table}[t]
\centering
\footnotesize
\setlength{\tabcolsep}{4pt}
\caption{Accessions audited but not processed into the corpus (sim.\ = simultaneous, w.p.\ = weakly paired).}
\label{tab:app_excluded}
\begin{tabularx}{\linewidth}{@{}llY@{}}
\toprule
Dataset & Role & Reason \\
\midrule
\datasetid{ds002338} & sim. & ROI series have zero variance in all fMRI runs \\
\datasetid{ds002734} & sim. & Author-preprocessed BOLD with an invalid spatial transform; atlas coverage collapses \\
\datasetid{ds004024} & w.p. & TMS study, outside the scope of passive and task recordings \\
\datasetid{ds004796} & w.p. & fMRI preprocessing incomplete \\
\datasetid{ds004917} & w.p. & fMRI preprocessing incomplete \\
\datasetid{ds005530} & w.p. & Six-channel EEG montage; ambiguous alignment of sleep recordings \\
\datasetid{ds005571} & w.p. & fMRI preprocessing incomplete \\
\bottomrule
\end{tabularx}
\end{table}

\paragraph{Benchmark inclusion.}
\Cref{tab:app_inclusion} lists, for the eight simultaneous datasets, the number of fMRI runs by timing status. Runs are excluded when no corresponding EEG or event file exists, or when the number of markers and volumes differs by more than the tolerance in \cref{app:timing}. All 1{,}024 included runs were converted successfully.

\begin{table}[t]
\centering
\footnotesize
\setlength{\tabcolsep}{4pt}
\caption{Runs by timing status. \emph{Included} runs form the benchmark.}
\label{tab:app_inclusion}
\begin{tabular}{@{}lrrr@{}}
\toprule
Dataset & Included & Marker mismatch & No EEG/events \\
\midrule
\datasetid{ds002158} & 114 & 1 & 21 \\
\datasetid{ds002336} & 48 & 4 & 3 \\
\datasetid{ds002725} & 102 & 2 & 0 \\
\datasetid{ds002739} & 48 & 0 & 0 \\
\datasetid{ds003768} & 250 & 4 & 1 \\
\datasetid{ds006033} & 5 & 0 & 1 \\
\datasetid{ds006040} & 276 & 0 & 4 \\
\datasetid{ds007216} & 181 & 4 & 2 \\
\midrule
Total & 1{,}024 & 15 & 32 \\
\bottomrule
\end{tabular}
\end{table}

\section{Pipeline}
\label{app:pipeline}
\begin{figure*}[t]
\centering
\begin{tikzpicture}[font=\scriptsize, >=Stealth,
  box/.style={draw=muted!55, rounded corners=2pt, fill=white, align=center, inner sep=3pt, minimum height=0.6cm, line width=0.4pt},
  ebox/.style={box, draw=eegc, line width=0.5pt},
  fbox/.style={box, draw=fmric, line width=0.5pt},
  arr/.style={->, line width=0.45pt, muted},
  earr/.style={->, line width=0.45pt, eegc},
  farr/.style={->, line width=0.45pt, fmric}]
  \fill[soft, rounded corners=4pt] (0,0) rectangle (3.9,4.0);
  \fill[eegc!8, rounded corners=4pt] (4.15,2.1) rectangle (12.45,4.0);
  \fill[fmric!8, rounded corners=4pt] (4.15,0) rectangle (12.45,1.9);
  \fill[soft, rounded corners=4pt] (12.7,0) rectangle (17.3,4.0);
  \node[font=\scriptsize\bfseries, anchor=north west] at (0.1,3.95) {Shared};
  \node[box, text width=3.3cm] (acc) at (1.95,3.15) {OpenNeuro accession\\(public BIDS tree)};
  \node[box, text width=3.3cm] (inv) at (1.95,2.0) {\textbf{1--2} inspect, inventory\\run registry, dataset role};
  \node[box, text width=3.3cm] (bids) at (1.95,0.8) {\textbf{3} bids\\validate; repair in a shadow copy};
  \draw[arr] (acc) -- (inv); \draw[arr] (inv) -- (bids);
  \node[font=\scriptsize\bfseries, text=eegc, anchor=north west] at (4.25,3.95) {EEG \textnormal{(stage 5)}};
  \node[ebox, text width=4.9cm] (e1) at (7.1,3.25) {raw: template subtraction, OBS, filter, ICA};
  \node[ebox, text width=4.9cm] (e2) at (7.1,2.75) {partly cleaned: missing steps only};
  \node[ebox, text width=4.9cm, minimum height=0.42cm] (e3) at (7.1,2.33) {author-cleaned: no cleaning};
  \node[ebox, text width=1.9cm] (e4) at (11.2,2.95) {20 common\\channels, 500\,Hz};
  \draw[earr] (e1.east) -- ++(0.35,0) |- (e4.west);
  \draw[earr] (e2.east) -- ++(0.35,0) |- (e4.west);
  \draw[earr] (e3.east) -- ++(0.35,0) |- (e4.west);
  \node[font=\scriptsize\bfseries, text=fmric, anchor=north west] at (4.25,1.85) {fMRI \textnormal{(stages 4, 6, 7)}};
  \node[fbox, text width=4.9cm] (f1) at (7.1,1.1) {raw BOLD: fMRIPrep 24.1.1, MNI, 2\,mm};
  \node[fbox, text width=4.9cm] (f2) at (7.1,0.45) {author-preprocessed volumes: used directly};
  \node[fbox, text width=1.9cm] (f3) at (11.2,0.78) {ROI extraction,\\any atlas};
  \draw[farr] (f1.east) -- ++(0.35,0) |- (f3.west);
  \draw[farr] (f2.east) -- ++(0.35,0) |- (f3.west);
  \draw[arr] (bids.east) -- ++(0.22,0) |- (4.15,3.0);
  \draw[arr] (bids.east) -- ++(0.22,0) |- (4.15,0.78);
  \node[font=\scriptsize\bfseries, anchor=north west] at (12.8,3.95) {Benchmark arrays};
  \node[ebox, text width=3.9cm] (c1) at (15.0,2.95) {$\mu$V, average reference,\\0.5--45\,Hz, 200\,Hz, run scale};
  \node[box, text width=3.9cm] (c0) at (15.0,1.87) {clock alignment: one marker\\per volume on the EEG clock};
  \node[fbox, text width=3.9cm] (c2) at (15.0,0.78) {high-pass, 2\,s grid,\\z-score per ROI};
  \draw[earr] (e4.east) -- (c1.west);
  \draw[farr] (f3.east) -- (c2.west);
  \draw[arr] (c0) -- (c2);
\end{tikzpicture}
\caption{\textbf{Pipeline.} Numbers are the stages of the command file (see text). The EEG branch is chosen per dataset from the state of the distributed recording (\cref{tab:app_corpus}); the fMRI branch runs fMRIPrep unless only author-preprocessed volumes exist. The benchmark arrays (right) are built once from the derivatives; the time of every fMRI volume on the EEG clock places the ROI series on a common 2\,s grid (\cref{app:timing}).}
\label{fig:app_pipeline}
\end{figure*}
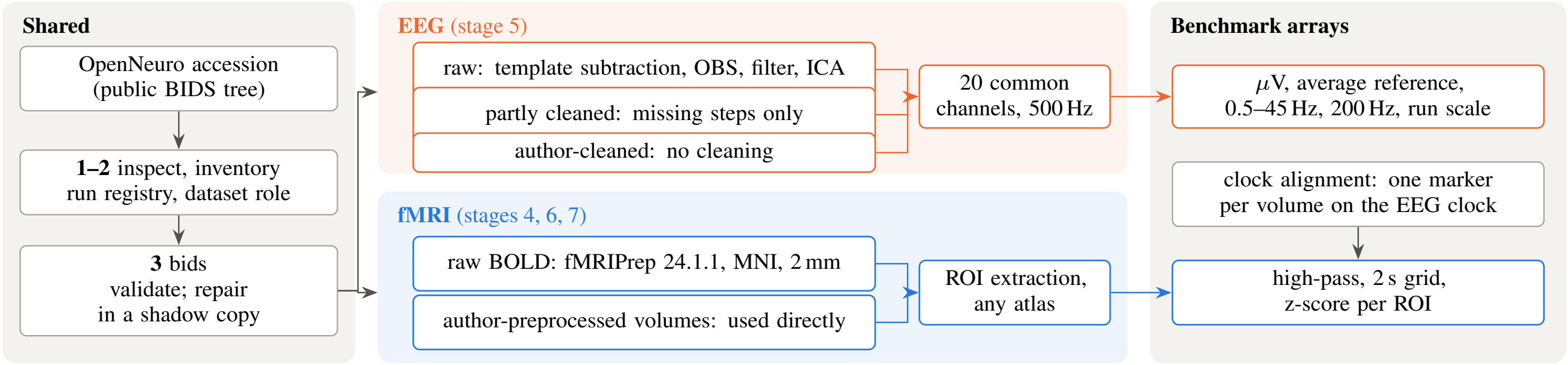

\Cref{fig:app_pipeline} shows the path of one accession through the pipeline and into the benchmark arrays.

\paragraph{Stages.}
The pipeline is driven by one command file with seven stages: (1) \emph{inspect} builds run-level registries of EEG and fMRI files; (2) \emph{inventory} assigns datasets to roles; (3) \emph{bids} validates each tree and writes fixes to a hard-linked shadow copy; (4) \emph{fmriprep} generates and runs one container command per subject; (5) \emph{eeg} runs the EEG branch selected by the source policy; (6) \emph{roi} and (7) \emph{atlas} extract ROI series. Completed subjects and runs are skipped on rerun, and every run writes a metadata file with the options that were applied.

\paragraph{Metadata repair.}
Fixes are limited to changes that cannot alter measured EEG or BOLD values: invalid URI placeholders, stale rows in scan indices, empty cells in tabular sidecars, problematic directory names, and duplicate compressed/uncompressed images when one is an exact duplicate. The public tree is never modified.

\paragraph{fMRI.}
fMRIPrep 24.1.1~\citep{esteban2019fmriprep}, output space MNI152NLin2009cAsym at 2\,mm, without surface reconstruction, without slice-timing correction, and without fieldmap-less distortion correction. Because slice timing is not corrected, the reference time of a volume is set explicitly during clock alignment (\cref{app:timing}) and is not shifted twice. \datasetid{ds002739} distributes BOLD already processed with FSL (70$\times$70$\times$32 voxels at about 3\,mm) and no usable anatomical image; ROI series are extracted from these volumes directly and no confound regression is available.

\paragraph{ROI extraction.}
Label atlases use a labels masker and probabilistic atlases a maps masker~\citep{abraham2014nilearn}, both resampled to the grid of the BOLD image (nearest neighbour for labels), with no smoothing, no detrending, and no standardization at this stage. Confounds are loaded from the fMRIPrep output with the strategy \{motion, high-pass, white matter/CSF\}: 24 motion parameters, the discrete-cosine high-pass regressors, and the mean white-matter and CSF signals. \Cref{tab:app_atlases} lists the atlases. Atlases defined in a template other than that of the BOLD image (all except the default) may be slightly misregistered at parcel borders. An atlas is added by one entry that names its image and its type.

\begin{table}[t]
\centering
\footnotesize
\setlength{\tabcolsep}{3pt}
\caption{Atlases used in the benchmark.}
\label{tab:app_atlases}
\begin{tabularx}{\linewidth}{@{}lrlY@{}}
\toprule
Atlas & ROIs & Type & Used by \\
\midrule
Schaefer-400 + Tian S3 & 450 & labels & default; Brain-JEPA \\
A424 & 424 & labels & BrainLM \\
DiFuMo-64 & 64 & maps & resolution study \\
Schaefer-1000 & 1{,}000 & labels & resolution study \\
Brainnetome-246 & 246 & labels & Brain-OF \\
\bottomrule
\end{tabularx}
\end{table}

\paragraph{From derivatives to benchmark arrays.}
The benchmark reads the derivatives once and writes one folder per run (\cref{tab:app_files}). For fMRI, the mean of each ROI series is removed and the series is high-pass filtered at 0.008\,Hz (second-order Butterworth, zero phase) at its native TR; this is in addition to the cosine regressors of the confound model. It is then linearly interpolated to a 2\,s grid whose first sample is the reference time of volume 0, and z-scored within the run. No low-pass filter is applied before interpolation; for the dataset with $\mathrm{TR}{=}1.28$\,s, signal between 0.25 and 0.39\,Hz can therefore alias. An ROI is valid in a run if its series is finite and non-constant. ROIs outside the field of view of a run are set to zero and recorded in a mask that is stored with the series; the models of this paper receive the zeros and do not use the mask.

\begin{table}[t]
\centering
\footnotesize
\setlength{\tabcolsep}{3pt}
\caption{\textbf{Benchmark arrays of one run.} $T$: EEG samples; $T_s$: seconds; $N$: grid samples; $R$: ROIs. The run table has one row per run.}
\label{tab:app_files}
\begin{tabularx}{\linewidth}{@{}llY@{}}
\toprule
File & Shape & Content \\
\midrule
\texttt{eeg} & $20\times T$ & 200\,Hz, average reference, 0.5--45\,Hz, divided by the run scale, clipped at $\pm15$ \\
\texttt{bandpower} & $T_s\times6\times20$ & log power per second in five bands and broadband \\
\texttt{fmri\_<atlas>} & $N\times R$ & ROI series on the 2\,s grid, z-scored per ROI \\
\texttt{fmri\_<atlas>\_valid} & $R$ & validity mask \\
\texttt{meta} & -- & run scale in $\mu$V, unit gain, EEG duration, time of the first grid sample \\
\texttt{feat\_<model>} & $T'\times D$ & cached foundation-model tokens with start, step, and span \\
\midrule
run table & -- & dataset, subject, session, task, TR, volumes, timing source and status, marker count, filled and extrapolated volumes, slice reference \\
volume times & per run & EEG-clock time of every fMRI volume \\
\bottomrule
\end{tabularx}
\end{table}

\section{EEG preprocessing}
\label{app:eeg}
\paragraph{Artifact removal.}
For datasets distributed as raw recordings (\datasetid{ds002158}, \datasetid{ds002336}, \datasetid{ds003768}, \datasetid{ds006040}, \datasetid{ds007216}) we apply sliding-template average artifact subtraction with 21 neighbouring epochs~\citep{allen2000imagingartifact}, 0.1--100\,Hz filtering, optimal-basis-set ballistocardiogram correction with three components~\citep{niazy2005obs}, average reference, and ICA with automatic removal of cardiac and ocular components, followed by resampling to 500\,Hz and selection of the common 20 channels (Fp1, Fp2, F3, F4, C3, C4, P3, P4, O1, O2, F7, F8, T7, T8, P7, P8, Fz, Cz, Pz, Oz). \datasetid{ds002725} and \datasetid{ds002739} are distributed after the authors' artifact correction and are only harmonized; for \datasetid{ds006033} the authors' pulse-artifact correction is kept and cardiac steps are skipped.

\paragraph{Harmonization.}
The unit of a recording is detected from the median robust standard deviation of its channels and converted to microvolts. The signal is re-referenced to the mean of the 20 channels, band-pass filtered at 0.5--45\,Hz (fourth-order Butterworth, zero phase), resampled to 200\,Hz with a polyphase filter, divided by the median robust channel standard deviation of the run, and clipped at $\pm 15$. One scale per run preserves the relative amplitude of the channels. Band power is the squared Hilbert envelope in delta (1--4), theta (4--8), alpha (8--13), beta (13--30), and gamma (30--45\,Hz), averaged over one second and log-transformed; broadband power is the log of the mean squared signal per second.

\paragraph{Residual gradient artifact.}
We check the artifact correction by comparing, during scanning, the spectral power at multiples of $1/\mathrm{TR}$ with the power midway between them (8--90\,Hz). Five datasets show no TR-periodic residue. Residue remains in \datasetid{ds002158}, \datasetid{ds003768}, and \datasetid{ds006033}, in which the correction template was built from markers whose period differs from TR. The nuisance baseline is not higher on these datasets: among the seven datasets with scores above chance it is lowest on \datasetid{ds002158} and \datasetid{ds003768} (0.55, against 0.58--0.65 on the others; \cref{tab:app_perds}).

\section{Clock alignment}
\label{app:timing}
\paragraph{Per-volume times.}
For each run we identify the scanner marker that is emitted once per volume; marker $i$ gives the acquisition onset of volume $i$. This one-to-one assignment is robust to gaps in the EEG recording, which would shift all later volumes under an ``offset $+\,i\times$TR'' rule. \Cref{tab:app_markers} gives the marker and the slice-timing reference per dataset. A run is used when the marker count differs from the volume count by at most 5 (15 for \datasetid{ds006033}, 6 for \datasetid{ds002725}). When markers are fewer than volumes, a gap between consecutive markers is filled only if it is an integer multiple of TR (within 0.25\,TR); remaining volumes after the last marker are extrapolated at TR spacing. When markers are more numerous, the first ones are used. For \datasetid{ds002739}, which has no volume marker, the offset is the median difference between stimulus times recorded on the EEG clock and stimulus onsets recorded on the fMRI clock, accepted when at least five events agree with a median absolute deviation below 0.25\,s; volumes are then placed at TR spacing from this offset.

\paragraph{Slice-timing reference.}
Since slice-timing correction is not applied, the slices of a volume are acquired over one TR after its marker. An ROI averages many slices, so each volume is assigned the time ``marker $+$ mean slice time'', using the slice timing in the BIDS sidecar when available and TR/2 otherwise.

\begin{table}[t]
\centering
\footnotesize
\setlength{\tabcolsep}{3pt}
\caption{Per-volume timing source, range of the marker count minus the volume count over included runs, and slice-timing reference (seconds after the volume marker). The count is exact in most runs; \datasetid{ds002725} is typically $-3$ or $-4$ (93 of 102 runs) and \datasetid{ds007216} $+1$ (125 of 181). $^\ast$Placed every TR by the authors' artifact-correction software; the scanner pulses in this dataset mark slices.}
\label{tab:app_markers}
\begin{tabularx}{\linewidth}{@{}lYcc@{}}
\toprule
Dataset & Volume marker & Markers $-$ volumes & Slice ref. \\
\midrule
\datasetid{ds002158} & \texttt{R128} annotation & 0 & 0.590 \\
\datasetid{ds002336} & \texttt{R128} annotation & $-5$ to $+1$ & 0.972 \\
\datasetid{ds003768} & \texttt{R128} annotation & 0 & 1.010 \\
\datasetid{ds006040} & \texttt{T\,1} annotation & $-1$ to $+2$ & TR/2 \\
\datasetid{ds007216} & \texttt{Tr/T} annotation & $-2$ to $+2$ & 0.953 \\
\datasetid{ds006033} & \texttt{Scan Start} annotation$^\ast$ & $+10$, $+11$ & 0.973 \\
\datasetid{ds002725} & TTL code in \texttt{events.tsv} & $-6$ to $+2$ & TR/2 \\
\datasetid{ds002739} & none (stimulus clock) & -- & TR/2 \\
\bottomrule
\end{tabularx}
\end{table}

In two datasets the EEG also contains clock-synchronization pulses at a different rate than the volumes. Using these in place of volume markers shifts the run offset by a median of 14.7\,s and 30.4\,s, respectively, which is enough to remove the lagged correlation in \cref{fig:lagwindow}a. Any pipeline for these data should verify that the chosen marker has one event per volume.

\paragraph{Lagged-correlation check.}
One-second log alpha power (8--13\,Hz) is averaged over eight posterior channels (O1, O2, Oz, P3, P4, Pz, P7, P8) and over 2\,s grid intervals; BOLD is the mean over all ROIs of the default atlas, after confound regression (``global BOLD''). Both series are high-pass filtered at 0.01\,Hz (second-order Butterworth, zero phase), and Pearson correlations are computed at delays from $-30$ to $+30$\,s in 2\,s steps. Correlations are Fisher-transformed, averaged within subject, and tested against zero across subjects with a one-sample $t$ test. The curves are shown in \cref{fig:lagwindow}a. The script stores the same curves for the other bands, for all channels, and for the seven cortical networks and the subcortex. The check detects offsets of several seconds or more, not errors within one TR, and it tests a dataset as a whole, not single runs.

\paragraph{Datasets with a marker mismatch.}
In two datasets the marker count differs from the volume count in most runs, and the lag curve does not show its trough at 6--8\,s. In \datasetid{ds002725} the logged scanner pulses are typically three or four fewer than the volumes, and the first pulse is taken as the first volume. In \datasetid{ds006033} the recording contains ten more volume periods than the stored series, and the first marker is taken as the first volume; the changelog of the dataset mentions dummy scans at the start of each session. Under these rules the offset of a run can be wrong by the duration of the unmatched volumes, that is, by 6--8\,s and 20\,s, respectively. Both datasets are kept, and \cref{tab:app_subsets} repeats the main comparison without them: every model scores higher (by 0.006--0.027), and the order is the same, with LaBraM features ahead of the scratch dual encoder, the three linear baselines, and the nuisance baseline.

\begin{table}[t]
\centering
\footnotesize
\setlength{\tabcolsep}{5pt}
\caption{\textbf{Same-run AUROC with and without the two datasets with a marker mismatch} (\etof\,/\,\ftoe, $K{=}8$, seed 97). \emph{Eight}: all datasets (\cref{tab:main}). \emph{Six}: without \datasetid{ds002725} and \datasetid{ds006033}. Best per column and direction in bold, second best underlined; the last two rows are means of three training seeds.}
\label{tab:app_subsets}
\begin{tabular}{@{}lcc@{}}
\toprule
Model & Eight & Six \\
\midrule
Nuisance & .585\,/\,.584 & .591\,/\,.592 \\
PCA-CCA & .609\,/\,.606 & .630\,/\,.629 \\
Ridge & .604\,/\,.609 & .626\,/\,.629 \\
HRF-Ridge & .616\,/\,.614 & .641\,/\,.633 \\
Dual enc. & \underline{.626}\,/\,\underline{.637} & \underline{.642}\,/\,\underline{.653} \\
\quad + LaBraM & \textbf{.647}\,/\,\textbf{.654} & \textbf{.669}\,/\,\textbf{.681} \\
\midrule
Dual enc., 3 seeds & .620\,/\,.633 & .636\,/\,.648 \\
\quad + LaBraM, 3 seeds & .647\,/\,.658 & .671\,/\,.684 \\
\bottomrule
\end{tabular}
\end{table}

\section{Retrieval protocol}
\label{app:protocol}
\paragraph{Valid windows.}
With grid spacing $g{=}2$\,s, a window at grid index $j$ has $s = t_0 - g/2 + g\,j$, where $t_0$ is the time of the first grid sample. It is valid when both $[s,s+W)$ lies within the fMRI series and $[s-L,s-L+W)$ lies within the EEG recording. Queries are taken every $W/2$ rounded to the grid, that is, every eight grid samples (16\,s) in the default setting.

\paragraph{Candidate construction.}
For the same-run regime, candidate positions are $j \pm (E + m\,W/g)$, $m=0,1,\dots$, where $E$ is the exclusion zone in grid samples (25 in the default setting); this lattice maximizes the number of mutually non-overlapping negatives (\cref{fig:overview}b). Valid positions are shuffled with a fixed seed and the first $K_{\max}-1$ are used, so that $K{=}2$ and $K{=}4$ use a prefix of the $K{=}8$ list. For the other regimes, negatives are sampled without replacement from non-overlapping windows of the respective pool. The exclusion zone is defined on the positions of the windows and does not depend on the lag.

\paragraph{Queries per dataset.}
A query is dropped for a given $K$ when fewer than $K{-}1$ valid negatives exist. \Cref{tab:app_queries} shows that this happens almost only in \datasetid{ds002336}, whose runs last at most 7\,min: 17\% of its queries are dropped at $K{=}8$, and 0.4\% overall. The dropped queries are spread over the run in the same way as the kept ones (49\% against 45\% lie in the middle half of the run), so dropping them does not favour windows near the run boundaries. \Cref{tab:app_regimecount} gives the totals per regime.

\begin{table}[t]
\centering
\footnotesize
\setlength{\tabcolsep}{4pt}
\caption{Same-run queries per direction and dataset in the default setting (five folds pooled), with the median run length.}
\label{tab:app_queries}
\begin{tabular}{@{}lrrrr@{}}
\toprule
Dataset & Run (min) & $K{=}2$ & $K{=}8$ & Dropped (\%) \\
\midrule
\datasetid{ds002158} & 8.0 & 3{,}302 & 3{,}302 & 0.0 \\
\datasetid{ds002336} & 6.9 & 955 & 795 & 16.8 \\
\datasetid{ds002725} & 9.2 & 4{,}462 & 4{,}459 & 0.1 \\
\datasetid{ds002739} & 25.7 & 4{,}560 & 4{,}560 & 0.0 \\
\datasetid{ds003768} & 15.0 & 12{,}496 & 12{,}496 & 0.0 \\
\datasetid{ds006033} & 29.6 & 473 & 473 & 0.0 \\
\datasetid{ds006040} & 6.3 & 6{,}073 & 6{,}073 & 0.0 \\
\datasetid{ds007216} & 9.8 & 6{,}437 & 6{,}437 & 0.0 \\
\midrule
All & & 38{,}758 & 38{,}595 & 0.4 \\
\bottomrule
\end{tabular}
\end{table}

\begin{table}[t]
\centering
\footnotesize
\caption{Queries per direction and regime in the default setting.}
\label{tab:app_regimecount}
\begin{tabular}{@{}lrrr@{}}
\toprule
Regime & $K{=}2$ & $K{=}4$ & $K{=}8$ \\
\midrule
Same run & 38{,}758 & 38{,}751 & 38{,}595 \\
Same subject & 38{,}710 & 38{,}710 & 38{,}710 \\
Same dataset & 38{,}346 & 38{,}346 & 38{,}346 \\
\bottomrule
\end{tabular}
\end{table}

\paragraph{Folds.}
Within each dataset, sorted subject identifiers are shuffled with a fixed seed and assigned to folds in turn; the validation subjects of an experiment are the test subjects of the next fold. \datasetid{ds006033} has three subjects and therefore three folds: in three of the five experiments one of its subjects is tested, one is used for validation, and one for training; in the other two experiments it contributes no test queries. Model selection uses up to 3{,}000 same-run validation queries per experiment.

\paragraph{Aggregation and intervals.}
AUROC is computed per query. The score of a dataset is the mean over its pooled queries, so that subjects with more or longer runs weigh more within a dataset; the reported score is the unweighted mean of the eight dataset scores. This describes unseen subjects of the included datasets and gives the three-subject dataset the same weight (one eighth) as the largest one. For the intervals, subjects are resampled with replacement within each dataset, the dataset scores are recomputed from the resampled queries, and the eight scores are averaged; the interval is the 2.5th to 97.5th percentile of 1{,}000 resamples. With three subjects the resampling of \datasetid{ds006033} has few distinct outcomes.

\paragraph{Nuisance baseline.}
The EEG feature is the log broadband power per second, averaged over the 20 channels, z-scored within the run, and averaged in three 10\,s bins (three values per window). The fMRI features are the mean of the z-scored ROI series over all ROIs and a DVARS-like quantity, the root mean square over ROIs of the difference between consecutive grid samples, z-scored within the run; both are averaged in the same three bins (six values per window). The model is the Ridge baseline of \cref{app:models} applied to these features, with the same selection of the penalty on the validation fold. It was not evaluated at other lags.

\paragraph{Out-of-range lag.}
The exclusion zone is defined on the window positions and does not grow with the lag. At $L{=}30$\,s the EEG query therefore overlaps, for 10\,s, the fMRI window of the negative that starts 50\,s before the positive, whenever that negative is part of the candidate set (35\% of the queries; 36\% in the \ftoe\ direction). \Cref{tab:app_lag30} separates the queries with and without such a negative: the AUROC over the queries without one differs from the reported value by at most 0.006, so the control values of \cref{tab:controls} do not depend on this overlap.

\begin{table}[t]
\centering
\footnotesize
\setlength{\tabcolsep}{3.5pt}
\caption{\textbf{Out-of-range lag ($L{=}30$\,s): effect of negatives that overlap the query in time} (\etof\,/\,\ftoe, $K{=}8$, seed 97; dataset-macro AUROC over the listed queries).}
\label{tab:app_lag30}
\begin{tabular}{@{}lccc@{}}
\toprule
Model & All queries & Without overlap & With overlap \\
\midrule
PCA-CCA & .564\,/\,.561 & .568\,/\,.562 & .560\,/\,.559 \\
Ridge & .563\,/\,.567 & .569\,/\,.565 & .554\,/\,.561 \\
Dual enc. & .558\,/\,.564 & .562\,/\,.563 & .551\,/\,.568 \\
\midrule
Queries & 38{,}088\,/\,38{,}088 & 24{,}824\,/\,24{,}491 & 13{,}264\,/\,13{,}597 \\
\bottomrule
\end{tabular}
\end{table}

\paragraph{Planted signal.}
For each run, a latent $z(t)$ is drawn at 1\,Hz as standard normal noise, low-pass filtered at 0.05\,Hz (second-order Butterworth, zero phase), and z-scored; its seed is derived from the run identifier. The EEG waveform is multiplied by $\exp(a\,z(t))$ with $a{=}0.3$, and $2a\,z$ is added to the log band power used by the linear baselines. For fMRI, $z$ is convolved with a double-gamma response (gamma shapes 6 and 16 with unit scale, undershoot ratio $1/6$), z-scored, sampled on the grid, and added with weight $3a$ to the first 10\% of the ROIs in atlas order. The same rule is applied to training and test subjects. Because the latent varies within a 30\,s window, it survives the per-window standardization of the dual encoder. The signal is added to the aligned arrays, so the test covers training and evaluation and not preprocessing or clock alignment.

\paragraph{Train-subject ranking.}
The same-run protocol is applied to up to 3{,}000 queries per experiment from the training subjects, drawn with a fixed seed.

\section{Model details}
\label{app:models}
\paragraph{Linear baselines.}
Features are standardized and reduced by PCA with components rescaled to unit variance. PCA-CCA searches EEG dimension $\{32,64\}$, fMRI dimension $\{32,64,128\}$, and CCA dimension $\{8,16,32\}$ with regularization 0.01; embeddings are canonical variates scaled by the square root of the canonical correlation. Ridge predicts 64 principal components of the target modality (fewer when the target has fewer dimensions) with penalty in $\{1,10,10^2,10^3,10^4\}$, in both directions; the score of a candidate is the cosine similarity between the prediction and its components. HRF-Ridge convolves the 1\,s band-power series with the double-gamma response of the planted-signal test (30\,s kernel, causal) before binning. Models are fit on up to 60{,}000 training windows taken at the query stride and selected by validation same-run AUROC.

\paragraph{Dual encoder.}
EEG encoder: Conv1d(20$\rightarrow$96, kernel 25, stride 5), GroupNorm, GELU, Conv1d(96$\rightarrow$192, kernel 9, stride 4), GroupNorm, GELU, sinusoidal positions, four pre-norm Transformer layers (width 192, four heads, feed-forward 768, dropout 0.1), mean pooling, LayerNorm, and a linear projection to 128 dimensions. A 30\,s window thus becomes 300 tokens. fMRI encoder: input dropout 0.1, a linear map from ROIs to 192 dimensions, sinusoidal positions, two Transformer layers, and the same pooling and projection, applied to the 15 grid samples of a window. Embeddings are L2-normalized.

\paragraph{Training batches.}
A batch holds 24 runs, drawn with replacement with probability proportional to the number of valid windows of the run, and 12 windows per run, drawn without replacement from all valid grid positions. Training windows of a run may therefore overlap. In the default loss, the negatives of a window are the windows of the same run in the batch whose start is at least $W{+}20$\,s away; closer windows are masked and count neither as positives nor as negatives, and a window without any allowed negative does not contribute to the loss. The two in-batch variants of \cref{tab:ablation} use all other windows of the batch as negatives, with or without this mask. The temperature is learned (initial value 0.07, constrained to $[0.01,1]$). \Cref{tab:app_hparams} lists the optimization settings. Training one fold takes about seven minutes on one GPU.

\begin{table}[t]
\centering
\footnotesize
\caption{Training settings of the dual encoder.}
\label{tab:app_hparams}
\begin{tabular}{@{}ll@{}}
\toprule
Batch & 24 runs $\times$ 12 windows \\
Optimizer & AdamW, lr $3{\times}10^{-4}$, weight decay 0.05 \\
 & (no decay on biases and normalization) \\
Schedule & 200 warm-up steps, cosine, max.\ 4{,}000 steps \\
Precision & bfloat16 autocast \\
Gradient clipping & 1.0 \\
Validation & every 250 steps, same-run AUROC, $K{=}8$ \\
Early stopping & patience 6 validations \\
Seeds & 97, 197, 297 \\
\bottomrule
\end{tabular}
\end{table}

\paragraph{Downstream probes.}
Fixed-feature probes apply PCA (128 components) and class-balanced logistic regression to the features of the linear baselines, without within-run standardization of band power. Neural probes use the encoders above with a linear classifier and class-balanced cross-entropy (2{,}000 steps, batch 128). The fusion probe concatenates the two encoder outputs before the classifier and trains both encoders; the ``both'' feature probe concatenates the EEG and fMRI features. Windows do not overlap.

\section{Foundation models}
\label{app:fm}
\Cref{tab:app_fm} summarizes how each pretrained model is used. All models are frozen, and each row of \cref{tab:main} is compared with the scratch encoder on the same atlas.

\begin{table*}[t]
\centering
\footnotesize
\setlength{\tabcolsep}{4pt}
\caption{\textbf{Foundation-model inputs and tokens.} \emph{Context}: the samples fed to the model for a window whose fMRI part starts at $s$. \emph{Tokens}: number of tokens that represent one 30\,s window.}
\label{tab:app_fm}
\begin{tabularx}{\linewidth}{@{}lL{0.20\linewidth}YL{0.17\linewidth}c@{}}
\toprule
Model & Released weights & Input & Context & Tokens \\
\midrule
CBraMod~\citep{wang2025cbramod} & pretrained model distributed with braindecode & 20 channels, 200\,Hz, 10\,s chunks, amplitudes in units of 100\,$\mu$V; one 200-d token per second (channel average) & the window only & 30 \\
LaBraM~\citep{jiang2024labram} & pretrained model distributed with braindecode & as above; channels identified by 10--20 names; one 200-d token per second (channel average) & the window only & 30 \\
Brain-OF~\citep{guo2026brainof}, EEG & base model (50M) & per-channel z-score; the model has no temporal tokens, so 2\,s sub-windows are encoded separately (256-d) & the window only & 15 \\
\midrule
Brain-JEPA~\citep{dong2024brainjepa} & checkpoint after 300 epochs & 450 ROIs $\times$ 160 samples, cortical ROIs reordered to the 17-network order expected by the model, global z-score; ROI-averaged 768-d token of the 32\,s patch that starts at $s$ (target encoder) & $[s-128,\,s+192)$\,s & 1 \\
\quad ``local'' & same & as above, but only the patch $[s,s+32)$\,s is visible, to the encoder trained on partial views & $[s,\,s+32)$\,s & 1 \\
BrainLM~\citep{caro2024brainlm} & ViT-MAE, 111M & 424 ROIs $\times$ 200 samples, ROI ordering and scaling as in the released code; 768-d average of the tokens in the time column of the 32\,s patch that starts at $s$ & $[s-152,\,s+248)$\,s & 1 \\
Brain-OF~\citep{guo2026brainof}, fMRI & base model (50M) & 246 ROIs $\times$ 64 samples, per-ROI z-score; pooled 256-d embedding of the context & $[s-48,\,s+80)$\,s & 1 \\
\bottomrule
\end{tabularx}
\end{table*}

\paragraph{Context and run boundaries.}
The context of an fMRI model extends beyond the retrieval window, and where it extends beyond the run it is filled with zeros. Windows near the start or the end of a run therefore receive a partly empty context, which could in principle encode the position of a window in the run. Contexts of candidates of the same query overlap in time: two windows 50\,s apart share most of a 320\,s context. This is part of why a context-wide summary cannot separate them (\cref{sec:fm_results}), and the ``local'' variant of Brain-JEPA removes it. We did not run a local variant for BrainLM, whose read-out is already local (\cref{tab:app_locality}), or for Brain-OF, which provides one pooled embedding per input.

\paragraph{Tokens and head.}
fMRI tokens are extracted every 8\,s; a window uses the token nearest to its start, at most 4\,s away. The cached tokens replace the corresponding encoder input: each feature is standardized over the batch, followed by input dropout, a linear map to 192 dimensions, and the Transformer, pooling, and projection of \cref{app:models} (four layers on the EEG side, two on the fMRI side). On the fMRI side the head receives a single token, so its Transformer layers act on a sequence of length one, that is, as a token-wise network without temporal mixing. The scratch fMRI encoder, in contrast, sees the 15 grid samples of the window.

\paragraph{Differences from pretraining.}
All fMRI inputs are on a 2\,s grid. BrainLM was pretrained on recordings with a TR of 0.72--0.735\,s~\citep{caro2024brainlm}, and Brain-JEPA on the same kind of data taken with a temporal stride of three, about 2.2\,s~\citep{dong2024brainjepa}; the mismatch in sampling interval is thus large for BrainLM and small for Brain-JEPA. Both papers scale the input by the median and interquartile range across participants. We scale each run separately, which differs from these population statistics. EEG is band-limited to 0.5--45\,Hz and to 20 channels.

\paragraph{Temporal-locality test.}
For runs sampled across datasets, we fit a ridge regression from the token to the first 20 principal components of the patch-averaged ROI signal at a given time shift, on 70\% of the runs, and report the mean $R^2$ of the first five components on the rest (\cref{tab:app_locality}). A high value at a non-zero shift can come from the token or from the autocorrelation of the ROI signal itself; the contrast between the two models, which are tested on signals with the same autocorrelation, is the informative part.

\begin{table}[t]
\centering
\footnotesize
\setlength{\tabcolsep}{5pt}
\caption{Linear read-out of the ROI signal from an fMRI token, as a function of the time shift between token and target patch ($R^2$).}
\label{tab:app_locality}
\begin{tabular}{@{}lccccc@{}}
\toprule
Shift (s) & $-64$ & $-32$ & 0 & $+32$ & $+64$ \\
\midrule
Brain-JEPA & .74 & .86 & .81 & .82 & .73 \\
BrainLM & .00 & .41 & .94 & .43 & .02 \\
\bottomrule
\end{tabular}
\end{table}

\paragraph{Cross-modal models that are not evaluated.}
\Cref{sec:related} cites several models that learn across EEG and fMRI. We evaluate released weights that can be used as frozen feature extractors for 20-channel EEG or for ROI series; among the cross-modal models this holds for Brain-OF. As of November 2026 we found no released weights for CATD~\citep{yao2024catd}, MCSP~\citep{wei2024mcsp}, or NeuroBind~\citep{yang2024neurobind}. NeuroBOLT~\citep{li2024neurobolt} releases weights, but as one synthesis model per target region (seven regions of DiFuMo-64), trained on resting-state recordings with a 26-channel montage and 16\,s EEG windows; it predicts one ROI series and does not provide an embedding of a window for the montage and atlases used here. Synthesis models can enter the protocol in the way of the Ridge baseline, by scoring each candidate against the predicted ROI series, but this requires retraining them on the benchmark folds, which we leave for future work.

\section{Additional results}
\label{app:results}
\begin{figure*}[t]
\centering
\includegraphics[width=\linewidth]{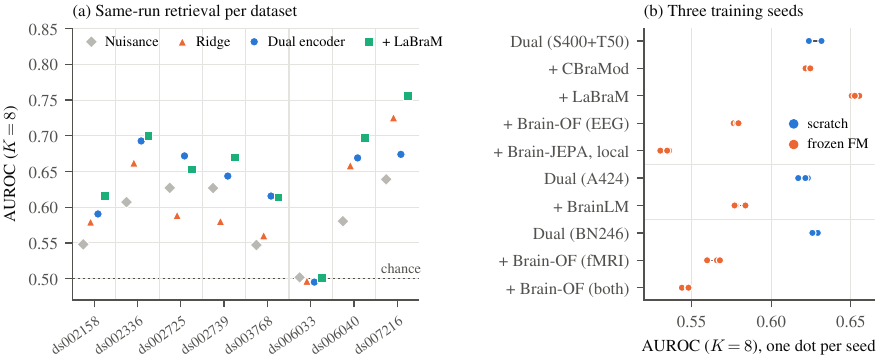}
\caption{(a) Same-run AUROC per dataset (mean of the two directions, seed 97; values in \cref{tab:app_perds}). (b) AUROC of the three training seeds for every model of \cref{tab:main} that was trained with three seeds; lines span the range. Seed variation is small compared with the differences between frozen foundation-model features and encoders trained from scratch.}
\label{fig:app_datasets}
\end{figure*}

\paragraph{Per-dataset results.}
\Cref{tab:app_perds} and \cref{fig:app_datasets}a report same-run AUROC per dataset; \cref{fig:app_datasets}b shows the three training seeds of each model. The dual encoder ranges from 0.59 to 0.69 in seven datasets; \datasetid{ds006033}, whose offset is uncertain (\cref{app:timing}), is at chance for every model. In the two datasets whose EEG was cleaned by the authors (\datasetid{ds002725}, \datasetid{ds002739}) the nuisance baseline is above the three linear baselines; in the five other datasets with scores above chance it is below them.

\begin{table*}[t]
\centering
\footnotesize
\setlength{\tabcolsep}{5pt}
\caption{\textbf{Same-run AUROC per dataset} (\etof\,/\,\ftoe, $K{=}8$, seed 97). Best per row and direction in bold, second best underlined.}
\label{tab:app_perds}
\begin{tabular}{@{}lcccccc@{}}
\toprule
Dataset & Nuisance & PCA-CCA & Ridge & HRF-Ridge & Dual encoder & + LaBraM \\
\midrule
\datasetid{ds002158} & .551\,/\,.545 & .580\,/\,.577 & .585\,/\,.574 & \underline{.595}\,/\,.577 & .586\,/\,\underline{.596} & \textbf{.609}\,/\,\textbf{.622} \\
\datasetid{ds002336} & .609\,/\,.605 & .675\,/\,.666 & .651\,/\,.673 & .677\,/\,.673 & \underline{.694}\,/\,\underline{.691} & \textbf{.701}\,/\,\textbf{.699} \\
\datasetid{ds002725} & .624\,/\,.630 & .591\,/\,.594 & .577\,/\,.600 & .595\,/\,.598 & \textbf{.660}\,/\,\textbf{.683} & \underline{.641}\,/\,\underline{.665} \\
\datasetid{ds002739} & .628\,/\,.625 & .572\,/\,.572 & .578\,/\,.582 & .591\,/\,.586 & \underline{.638}\,/\,\underline{.650} & \textbf{.667}\,/\,\textbf{.672} \\
\datasetid{ds003768} & .547\,/\,.547 & .561\,/\,.564 & .557\,/\,.564 & .566\,/\,.564 & \textbf{.607}\,/\,\textbf{.624} & \underline{.606}\,/\,\underline{.622} \\
\datasetid{ds006033} & \underline{.509}\,/\,.495 & .496\,/\,.483 & .495\,/\,\underline{.499} & .487\,/\,\textbf{.513} & .492\,/\,.498 & \textbf{.516}\,/\,.486 \\
\datasetid{ds006040} & .578\,/\,.583 & .661\,/\,.659 & .660\,/\,.656 & \underline{.674}\,/\,.666 & .664\,/\,\underline{.674} & \textbf{.690}\,/\,\textbf{.704} \\
\datasetid{ds007216} & .633\,/\,.645 & .733\,/\,\underline{.735} & .724\,/\,.727 & \underline{.740}\,/\,\underline{.735} & .666\,/\,.682 & \textbf{.744}\,/\,\textbf{.767} \\
\bottomrule
\end{tabular}
\end{table*}

\paragraph{Training seeds.}
\Cref{tab:app_seeds} gives the mean and standard deviation over three training seeds for every dual-encoder variant used in the paper (foundation-model rows are in \cref{tab:main} and \cref{fig:app_datasets}b). The standard deviation is 0.002--0.005 in the default setting and its variants and largest for 60\,s windows (0.008). The conclusions drawn from seed 97 hold for the means: in-batch negatives lose seven to eight points, the atlas changes the result by less than one point, the default lag exceeds $L{=}0$\,s by less than the seed variation and $L{=}12$\,s by one point, and the out-of-range lag and the planted signal are stable across seeds.

\begin{table*}[t]
\begin{minipage}[t]{0.47\linewidth}
\centering
\footnotesize
\setlength{\tabcolsep}{4pt}
\caption{Dual-encoder variants: same-run AUROC, mean $\pm$ standard deviation over three training seeds ($K{=}8$ unless noted; the last two rows use the other negative regimes).}
\label{tab:app_seeds}
\begin{tabular}{@{}lcc@{}}
\toprule
Variant & \etof & \ftoe \\
\midrule
Default & .620 $\pm$ .005 & .633 $\pm$ .004 \\
\midrule
In-batch negatives, exclusion mask & .537 $\pm$ .003 & .549 $\pm$ .004 \\
In-batch negatives, no mask & .547 $\pm$ .004 & .559 $\pm$ .004 \\
No per-window standardization & .619 $\pm$ .003 & .632 $\pm$ .003 \\
\midrule
Atlas: A424 & .614 $\pm$ .002 & .627 $\pm$ .004 \\
Atlas: DiFuMo-64 & .618 $\pm$ .002 & .631 $\pm$ .002 \\
Atlas: Brainnetome-246 & .621 $\pm$ .002 & .634 $\pm$ .002 \\
Atlas: Schaefer-1000 & .616 $\pm$ .003 & .627 $\pm$ .003 \\
\midrule
Lag $L{=}0$\,s & .618 $\pm$ .002 & .629 $\pm$ .002 \\
Lag $L{=}12$\,s & .609 $\pm$ .002 & .621 $\pm$ .002 \\
Lag $L{=}30$\,s (control) & .557 $\pm$ .001 & .565 $\pm$ .000 \\
Planted signal & .974 $\pm$ .001 & .974 $\pm$ .000 \\
\midrule
Window 10\,s ($K{=}4$) & .575 $\pm$ .003 & .590 $\pm$ .002 \\
Window 30\,s ($K{=}4$) & .618 $\pm$ .003 & .633 $\pm$ .004 \\
Window 60\,s ($K{=}4$) & .635 $\pm$ .008 & .654 $\pm$ .006 \\
\midrule
Regime: same subject & .623 $\pm$ .006 & .632 $\pm$ .004 \\
Regime: same dataset (seven datasets) & .649 $\pm$ .003 & .656 $\pm$ .003 \\
\bottomrule
\end{tabular}
\end{minipage}\hfill
\begin{minipage}[t]{0.47\linewidth}
\centering
\footnotesize
\setlength{\tabcolsep}{4pt}
\caption{AUROC (\etof\,/\,\ftoe) by negative regime and $K$ (seed 97).}
\label{tab:app_regimes}
\begin{tabular}{@{}llccc@{}}
\toprule
Model & Regime & $K{=}2$ & $K{=}4$ & $K{=}8$ \\
\midrule
Ridge & same run & .606/.609 & .605/.610 & .604/.609 \\
 & same subject & .601/.602 & .603/.609 & .602/.610 \\
 & same dataset & .618/.626 & .619/.626 & .618/.627 \\
Dual enc. & same run & .620/.640 & .623/.638 & .626/.637 \\
 & same subject & .624/.634 & .629/.637 & .630/.637 \\
 & same dataset & .653/.658 & .652/.661 & .653/.659 \\
Nuisance & same run & .582/.581 & .581/.581 & .585/.584 \\
 & same subject & .573/.575 & .574/.578 & .573/.578 \\
 & same dataset & .588/.589 & .589/.588 & .589/.589 \\
\bottomrule
\end{tabular}

\vspace{1.4em}
\centering
\footnotesize
\setlength{\tabcolsep}{4pt}
\caption{Same-run AUROC (\etof\,/\,\ftoe). Top: lag ($W{=}30$\,s, $K{=}8$). Bottom: window length ($L{=}6$\,s, $K{=}4$). Dual-encoder values are seed 97; three-seed means are in \cref{tab:app_seeds}. Within each block, the best value per column and direction is in bold and the second best underlined.}
\label{tab:app_lagwin}
\begin{tabular}{@{}rccc@{}}
\toprule
$L$ (s) & PCA-CCA & Ridge & Dual encoder \\
\midrule
0 & .584\,/\,.584 & .585\,/\,.584 & \underline{.621}\,/\,\underline{.630} \\
2 & .595/.593 & .598/.597 & -- \\
4 & \underline{.603}\,/\,\underline{.604} & \textbf{.611}\,/\,\underline{.608} & -- \\
6 & \textbf{.609}\,/\,\textbf{.606} & \underline{.604}\,/\,\textbf{.609} & \textbf{.626}\,/\,\textbf{.637} \\
8 & .599/.596 & .598/.597 & -- \\
10 & .592/.591 & .591/.595 & -- \\
12 & .592/.590 & .596/.595 & .611/.621 \\
30 & .564/.561 & .563/.567 & .558/.564 \\
\midrule
$W$ (s) & & & \\
\midrule
10 & .549/.547 & .552/.552 & .573/.589 \\
20 & .584/.586 & .590/.591 & -- \\
30 & \underline{.609}\,/\,\underline{.606} & \underline{.605}\,/\,\underline{.610} & \underline{.621}\,/\,\underline{.637} \\
60 & \textbf{.632}\,/\,\textbf{.630} & \textbf{.622}\,/\,\textbf{.643} & \textbf{.641}\,/\,\textbf{.660} \\
\bottomrule
\end{tabular}
\end{minipage}
\end{table*}

\paragraph{Regimes and candidate-set size.}
\Cref{tab:app_regimes} shows that AUROC is stable across $K$, as intended. The same-dataset regime is defined on seven datasets (160 subjects), because the three-subject dataset has a single test subject per fold; on these seven datasets same-run AUROC at $K{=}8$ is 0.645/0.657 (dual encoder), 0.619/0.625 (Ridge), and 0.596/0.597 (nuisance), so the regimes differ by at most one point for models trained or fitted with same-run structure. In the same-subject and same-dataset regimes the candidates come from different runs and are standardized with the statistics of their own run; the statement of \cref{tab:leakage} that standardization is identical for all candidates applies to the same-run regime. With $K{=}16$, which can be filled in five datasets only, Ridge obtains 0.592/0.597 AUROC and R@1 0.111/0.124 (chance 0.0625).

\begin{figure*}[t]
\centering
\includegraphics[width=0.9\linewidth]{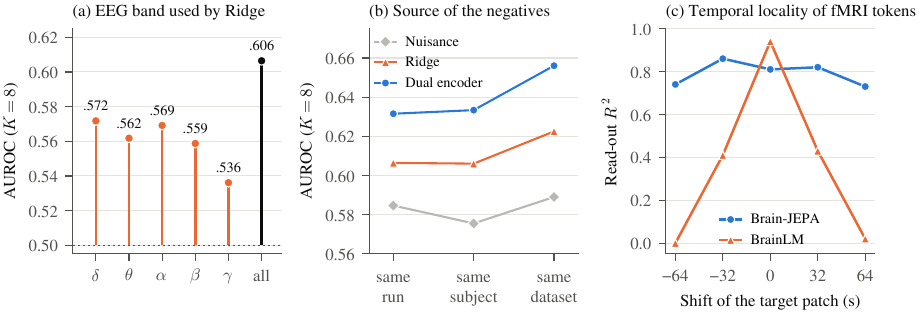}
\caption{(a) Ridge baseline restricted to one EEG band (AUROC, mean of the two directions). (b) AUROC at $K{=}8$ by source of the negatives; the same-dataset regime is computed on seven datasets (see text). (c) Linear read-out of the ROI signal from an fMRI token as a function of the time shift between the token and the target patch (\cref{tab:app_locality}).}
\label{fig:app_ablations}
\end{figure*}

\paragraph{EEG bands.}
Using a single band in the Ridge baseline (\cref{fig:app_ablations}a) gives \etof\ AUROC of 0.575 (delta), 0.564 (theta), 0.568 (alpha), 0.559 (beta), and 0.539 (gamma), against 0.604 with all five. No single band explains the result, and low frequencies carry the most.

\paragraph{Lag and window length.}
\Cref{tab:app_lagwin} gives the values plotted in \cref{fig:lagwindow}b--c. The number of valid queries changes by at most 0.1\% for $L\le 12$\,s and by 1.5\% at 30\,s. Window lengths are compared at $K{=}4$; the exclusion zone and the query stride scale with $W$, so the sets of queries and candidates differ between window lengths, and the curves describe the protocol at each length and not a controlled change of the signal-to-noise ratio alone.

\begin{figure*}[t]
\centering
\includegraphics[width=0.9\linewidth]{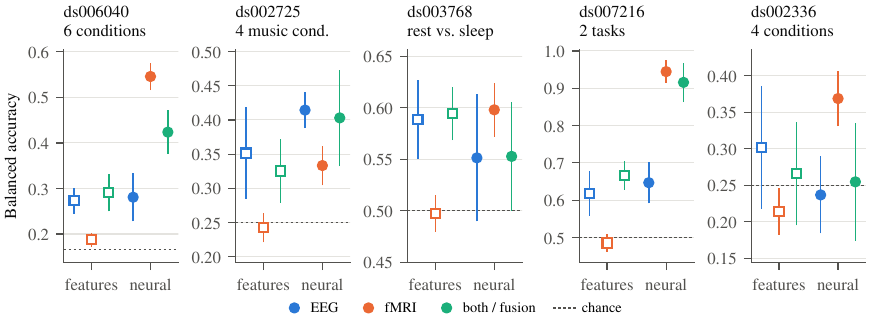}
\caption{Downstream decoding (\cref{tab:app_downstream}): balanced accuracy with the standard deviation over five folds. Open squares: logistic regression on features; filled circles: encoders trained from scratch.}
\label{fig:app_downstream}
\end{figure*}

\paragraph{Downstream decoding.}
\Cref{tab:app_downstream} gives the results summarized in \cref{sec:downstream}, and \cref{fig:app_downstream} shows the same values with their variation over folds.

\begin{table*}[t]
\centering
\footnotesize
\setlength{\tabcolsep}{5pt}
\caption{\textbf{Downstream decoding of run-level task labels} (balanced accuracy, mean over five folds, same windows and folds as retrieval). \emph{Features}: logistic regression on band-power and ROI features. \emph{Neural}: the encoders of \cref{sec:models} trained from scratch with a classification head. \emph{Run audit}: a classifier that sees only the position of the window in the run and the run length (see text); it is not a model. Best model per row in bold, second best underlined.}
\label{tab:app_downstream}
\begin{tabular}{@{}llccccccc@{\hspace{14pt}}c@{}}
\toprule
& & & \multicolumn{3}{c}{Features} & \multicolumn{3}{c}{Neural} & \\
\cmidrule(lr){4-6}\cmidrule(lr){7-9}
Dataset & Task & Chance & EEG & fMRI & Both & EEG & fMRI & Fusion & Run audit \\
\midrule
\datasetid{ds006040} & 6 conditions & .167 & .273 & .187 & .291 & .281 & \textbf{.546} & \underline{.424} & .206 \\
\datasetid{ds002725} & 4 music conditions & .250 & .351 & .243 & .325 & \textbf{.414} & .333 & \underline{.403} & .486 \\
\datasetid{ds003768} & rest vs.\ sleep & .500 & .589 & .497 & \underline{.594} & .551 & \textbf{.598} & .553 & 1.000 \\
\datasetid{ds007216} & 2 tasks & .500 & .618 & .485 & .666 & .647 & \textbf{.945} & \underline{.916} & .957 \\
\datasetid{ds002336} & 4 conditions & .250 & \underline{.302} & .214 & .266 & .237 & \textbf{.369} & .255 & .514 \\
\bottomrule
\end{tabular}
\end{table*}

\paragraph{Downstream decoding: run-level audit.}
The labels of \cref{tab:app_downstream} are assigned per run. To show how strongly they are tied to acquisition structure, the last column of the table reports a logistic regression on two quantities that no signal model observes: the position of the window within the run and the run length. It is an audit, not a baseline. In four of the five tasks it is far above chance, and where run length differs between conditions it is perfect, which is why downstream accuracy is treated as a utility check only.

\section{Implementation and reproducibility}
\label{app:compute}
\paragraph{Code.}
The code has two parts. The \emph{pipeline} (\cref{app:pipeline}) turns public accessions into derivatives: preprocessed BOLD, ROI series per atlas, and cleaned EEG in the common montage. The \emph{benchmark} builds the arrays of \cref{tab:app_files} from the derivatives, defines folds and candidates, and trains and evaluates all models. All experiments run from one configuration file that fixes the default setting; every ablation overrides one field.

\paragraph{Determinism.}
Folds, candidate sets, and the planted signal depend only on the arrays, on two fixed seeds, and on the run identifiers, so every model is evaluated on the same queries and negatives. The training seed controls model initialization and batch order. Each result folder stores the full configuration, the candidate table, and one row per query, direction, regime, and $K$; the tables of this paper are aggregated from these rows.

\paragraph{Compute.}
Downloading and preprocessing (metadata repair, EEG preprocessing, fMRIPrep, ROI extraction, and reruns of failed cases) were performed on a workstation with 28 CPU cores and 64\,GB of memory and took about one to two months in total. The benchmark arrays (EEG, band power, ROI series for all atlases) occupy 16\,GB. Linear baselines run on CPU. Each dual-encoder fold was trained on one NVIDIA RTX PRO 6000 or RTX A6000 GPU in about seven minutes.

\paragraph{Licences and acknowledgements.}
The 16 source datasets were obtained from the OpenNeuro database, where they are distributed under CC0; they are cited by their versioned records (\cref{tab:app_corpus}). Data of \datasetid{ds005795} was provided by the human brain imaging group of the Combinatorial NeuroImaging (CNI) core facility at the Leibniz Institute for Neurobiology (LIN) Magdeburg. Pretrained models are used under the terms of their releases: LaBraM and CBraMod as distributed with braindecode (BSD 3-Clause; the original repositories are released under the MIT licence and the CBraMod weights under Apache 2.0), BrainLM under CC BY-NC-ND 4.0, and Brain-OF with weights under CC BY-NC 4.0 and code under Apache 2.0. The Brain-JEPA repository does not state a licence. fMRIPrep is released under Apache 2.0.

\end{document}